\documentclass[aps,prd,nofootinbib,twocolumn,superscriptaddress,preprintnumbers,letterpaper,natbib,nofootinbib,floatfix]{revtex4-2}

\def\@make@capt@title#1#2{
  \noindent
  #1\ #2\par
}
\makeatother
\newcommand{\PhiL}{\raisebox{0pt}[0pt][0pt]{$\left(\rule[-1.3\normalbaselineskip]{0pt}{3\normalbaselineskip}\right.$}}
\newcommand{\PhiR}{\raisebox{0pt}[0pt][0pt]{$\left.\rule[-1.3\normalbaselineskip]{0pt}{3\normalbaselineskip}\right)$}}

\usepackage{longtable}
\usepackage{booktabs}
\usepackage{color}
\usepackage{graphicx}
\usepackage[usenames,dvipsnames]{xcolor}
\usepackage{multirow}
\usepackage{braket}
\usepackage{amsfonts}
\usepackage{mathtools}
\usepackage{stackengine}
\usepackage{feynmp-auto}
\usepackage[compat = 1.0.0]{tikz-feynman}
\usepackage{dcolumn}
\usepackage{bm}
\usepackage{tikz}
\usepackage{slashed}
\usepackage{hyperref}
\usepackage{cleveref}
\usepackage{gensymb}
\usepackage{float}

\begin{document}

\preprint{WSU-HEP-2603}
\preprint{EFI-26-7}

\title{Weakly Magical Unitarity Triangles}

\author{Cem M. Ayber}
\affiliation{%
 Carleton University, 1125 Colonel By Drive, Ottawa, Ontario K1S 5B6, Canada}%
\author{Marcela Carena}
\affiliation{%
Perimeter Institute for Theoretical Physics, Waterloo, Ontario N2L 2Y5, Canada}%
\affiliation{%
Physics Department and Enrico Fermi Institute, University of Chicago, Chicago, IL 60637, USA}%
\affiliation{Kavli Institute for Cosmological Physics, University of Chicago, Chicago, IL 60637, USA}
\affiliation{Fermi National Accelerator Laboratory, Batavia, Illinois, 60510, USA}
\author{Seyda Ipek}
\affiliation{%
 Carleton University, 1125 Colonel By Drive, Ottawa, Ontario K1S 5B6, Canada}%

\author{Corbin~Pacheco}
\affiliation{%
Department of Physics \& Astronomy, Wayne State University,
Detroit, MI 48201, USA}%
\author{Nausheen R. Shah}
\affiliation{%
Department of Physics \& Astronomy, Wayne State University,
Detroit, MI 48201, USA}%
\author{Carlos E.M. Wagner}
\affiliation{%
Perimeter Institute for Theoretical Physics, Waterloo, Ontario N2L 2Y5, Canada}%
\affiliation{%
Physics Department and Enrico Fermi Institute, University of Chicago, Chicago, IL 60637, USA}%
\affiliation{Kavli Institute for Cosmological Physics, University of Chicago, Chicago, IL 60637, USA}
\affiliation{High Energy Physics Division, Argonne National Laboratory, Argonne, IL 60439, USA}

 \date{\today}

\begin{abstract}
The origin of the observed pattern of fermion mixing is unknown. We ask whether this pattern is reflected in nonstabilizerness, or quantum magic. 
To probe this connection, we construct rephasing-invariant states from the flavor
coefficients of charged-current amplitudes in flavor-changing transitions $i\leftrightarrow f$. We show that the magic of
each state, measured by its stabilizer R\'enyi-2 entropy, depends only
on the normalized area of the corresponding unitarity triangle and
decreases as that area grows. Since the average magic vanishes at trimaximal mixing, where all six
triangles are equilateral, we impose the observed mixing hierarchies
and determine the value of the $CP$-violating phase at the magic
minimum in each sector. For the CKM matrix, the
minimum gives nearly right-angled $ut$ and $db$ triangles with a common
angle $\alpha\simeq87^\circ$, and $\delta_{\rm CP}\simeq\gamma
\simeq70^\circ$, less than $5^\circ$ above both the direct determination of
$\gamma$ and the global fit for $\delta_{\rm CP}$. For either mass ordering in the PMNS matrix, the magic minimum lies close to maximal $CP$-violation,  $ | \sin \delta_{\rm CP}| = 1  $.
This agrees with the best fit for inverted ordering  ($\delta_{\rm CP} \simeq 274^\circ$). For normal ordering, which recent global analyses favor, the best fit lies closer to the $CP$-conserving point, although  $| \sin \delta_{\rm CP}| \simeq 1 $ is not excluded. The DUNE and Hyper-Kamiokande experiments will test the magic prediction for near-maximal leptonic \(CP\) violation in the future.

\end{abstract}
\maketitle
\newpage

\section{Introduction}

The Cabibbo--Kobayashi--Maskawa (CKM) and Pontecorvo--Maki--Nakagawa--Sakata (PMNS) matrices in the Standard Model (SM) encode the mismatch between the up- and down-type quark mass eigenstates, and between the charged-lepton and neutrino mass eigenstates, respectively. Their three mixing angles and $CP$-violating phase are free parameters of the SM, with strikingly different measured patterns: quark mixing is strongly hierarchical, with two mixing angles much
smaller than the Cabibbo angle, whereas only one mixing angle is
small in the lepton sector.
The origin of these patterns remains unknown, motivating the search for structures that may characterize the observed fermion mixing and $CP$-violating phases.

Quantum-information concepts have recently found broad application in particle
physics, particularly through studies of entanglement and related quantum
observables, see Refs.~\cite{Barr:2024djo,Aguilar-Saavedra:2025cej,Afik:2025ejh} for reviews.
Entanglement has also been used to characterize the structure of SM and
beyond-the-SM interactions and their underlying symmetries
\cite{Cervera-Lierta:2017tdt,Beane:2018oxh,Low:2021ufv,Carena:2023vjc,Liu:2023bnr,Chang:2024wrx,Hu:2025lua,Carena:2025wyh,Lyu:2025lja,McGinnis:2025brt,McGinnis:2025iab,McGinnis:2025xgt,Garrido:2025xpk,Liu:2025bgw,Liu:2025pny,Low:2026mxh,Chang:2026xif},
and applied to flavored and weak-decay systems
\cite{Ashby-Pickering:2022umy,Kowalska:2024kbs,Cheng:2025zcf}. More generally, information-theoretic quantities such as R\'enyi entropies are widely used to characterize physical systems and processes \cite{Ozawa_2024}. Stabilizer R\'enyi entropy was introduced in quantum information theory as a measure of {\it nonstabilizerness}, or {\it quantum magic}, a resource for quantum computation \cite{Leone:2021rzd,Emerson:2013zse,Roman:2026mcy,Qian:2025oit,Liu:2026nah}. Magic has been found to encode nontrivial features of physical systems and dynamics, including characteristic behavior across physical phase transitions \cite{Collura:2026hlz,Xiao:2026zia,Sierant:2026vfl,Goto:2021anl,Vardhan:2025oyx,Cao:2024kea,Basu:2025uxw,Catalano:2024bdh,Ding:2025nua,Zhang:2025rky}, suggesting that it may also probe physical structure. Its role in particle physics has also recently begun to be explored \cite{White:2024nuc,Chernyshev:2024pqy,Liu:2025iwh,Liu:2025qfl,Gargalionis:2025iqs,Gargalionis:2026onv,Busoni:2025dns,Li:2026zum, Liu:2026gju}. Importantly, unlike entanglement, magic depends on both the quantum state and the operators, hence the measurements/interactions, defining the physical system.

Flavor physics provides a particularly interesting setting in this respect. The mass eigenstates provide a natural basis, while
charged-current interactions, which couple the up- and down-mass sectors, probe coherent combinations of those states. 
This naturally raises the question of whether magic can characterize the physical information encoded in this structure.

However, flavor states constructed from the CKM and PMNS matrices are ambiguous under fermion-field rephasings, 
equivalent to different parameterizations of the mixing matrices. 
We analyze this reparameterization dependence and its physical interpretation in a longer companion work~\cite{Longpaper}. Here we focus on the charged-current amplitude for a flavor-changing
transition $i\leftrightarrow f$, in which the contributions of intermediate
mass eigenstates add coherently. We use the products of mixing-matrix
elements that weight these contributions to construct a rephasing-invariant
\emph{path state} for the transition. The same flavor coefficients enter every amplitude
in which a single charged-current chain connects these external
flavors, including both tree-level scattering and the one-loop
flavor-changing fermion self-energy. The path states, and hence their magic, are
therefore properties of the mixing matrix rather than of any particular process. Thus the path states are not intended to represent physical states, but rather provide a mathematical framework for characterizing the flavor information encoded in such amplitudes. 

Remarkably, the magic of these path states admits a direct geometric interpretation in terms of the shapes of the corresponding normalized unitarity triangles. In particular, we show that minimizing path-state magic is equivalent to maximizing the normalized unitarity-triangle area. This relates magic to the ratio of the common \(CP\)-odd Jarlskog invariant to a channel-dependent \(CP\)-even normalization. 

Let us emphasize that unrestricted magic minimization favors equilateral triangles and trimaximal mixing (CKM or PMNS matrix elements $|U_{ij}|^2 = 1/3$), which lead to zero magic, so the observed mixing hierarchy must be supplied as input. We therefore investigate the average magic over the six triangles under three constraints encoding this hierarchy.
Under these constraints, we find an interestingly close correspondence between the path-state magic and the experimentally measured mixing parameters. 
As the physical $CP$ phase is varied, magic develops pronounced minima at similar phase values across the relevant flavor channels. In the quark sector, the magic minima in the two relevant channels, $d \leftrightarrow b$ and $u \leftrightarrow t$, nearly coincide and lie within 5$^\circ$ of the measured CKM phase. In the lepton sector, they favor a nearly maximal phase,
$\delta_{\rm CP}\simeq 3\pi/2$.  This is close to the current best-fit value assuming inverted ordering (IO), and about $2\sigma$ away from the one obtained assuming normal ordering (NO), which recent global analyses prefer~\cite{Esteban:2024eli,JUNO:2026tap,Beccaria:2026uzw}.

The remainder of this paper is organized as follows. In Sec.~\ref{sec:magic}, we briefly review stabilizer states and the stabilizer R\'enyi entropy used to quantify magic. In Sec.~\ref{sec:SMmagic}, we construct the rephasing-invariant path states associated with flavor-changing weak transitions, relate their magic to normalized unitarity-triangle areas, and study 

their dependence on the CKM and PMNS parameters. We discuss these results in  Sec.~\ref{sec:discussion} and give our conclusions. Additional derivations, figures and numerical results are presented in the appendices.

\section{Stabilizers and Magic}
\label{sec:magic}

We begin by briefly reviewing the stabilizer formalism and the definition of magic needed for our analysis. Stabilizer states are a class of quantum states that can be efficiently simulated classically \cite{Gottesman:1998hu,Aaronson:2004xuh,Briegel:2009inn}. Magic, or nonstabilizerness, quantifies the departure from this stabilizer structure. Below we provide the relevant definitions for a single qudit of dimension $d$ ~\cite{Leone:2021rzd,Wang:2023uog,Hostens:2005svl,Gheorghiu:2011awf}.

The stabilizer structure is defined with respect to a choice of generalized Pauli operators, which for a single qudit are provided by the Weyl--Heisenberg (WH) group. Its elements are generated by the shift and clock operators
\begin{equation}
X|k\rangle=|k+1\rangle\, ,\qquad Z|k\rangle=\omega^k|k\rangle \,, \label{eq:shift-clock}
\end{equation}
where $k=0,\ldots,d-1$, $\omega=e^{2\pi i/d}$, and addition is understood modulo $d$. The WH operators are then defined as
\begin{equation}
D_{ab}=(-\sqrt{\omega})^{ab}X^aZ^b\equiv P_\mu\, , \qquad a,b\in\mathbb Z_d\, , \label{eq:WH-operators}
\end{equation}
where $\mu=1,\ldots,d^2$ labels the generalized Pauli operators and $D_{00}=I$. For $d=2$, these reduce, up to phase conventions, to the familiar Pauli operators.

We quantify magic using the stabilizer $\alpha$-R\'enyi entropy \cite{Leone:2021rzd,Wang:2023uog}. For a pure state $|\psi\rangle$ in a Hilbert space of dimension $d$, the $\alpha$-R\'enyi stabilizer entropy is defined as
\begin{equation}
M_\alpha(|\psi\rangle) = \frac{1}{1-\alpha} \log_2\!\left[ \frac{1}{d} \sum_{P_\mu} \left|\langle\psi|P_\mu|\psi\rangle\right|^{2\alpha} \right]\, ,\label{eq:SRE-general}
\end{equation}
where $\alpha > 0$ and $\alpha\neq 1$. Here the sum runs over the generalized Pauli operators defined in Eq.~\eqref{eq:WH-operators}. In this work, we use the stabilizer R\'enyi-2 entropy, with $\alpha=2$.
Stabilizer states have $M_2=0$, while $M_2>0$ signals magic.

We now apply this framework to flavor physics by constructing rephasing-invariant path states associated with physical flavor-transition amplitudes and studying their magic.

\section{Rephasing Invariant Path States}
\label{sec:SMmagic}

\begin{table}[t] 
\centering
\renewcommand{\arraystretch}{1.25}
\begin{ruledtabular}
\begin{tabular}{c c c c} 
Parameter
& CKM
& PMNS (NO)
& PMNS (IO)
\\
\hline
$\delta_{\rm CP} (^\circ)  $ &
$66.1\pm1.4$ &
$212^{+26}_{-41}$ &
$274^{+22}_{-25}$ \\

$\theta_{12}(^\circ)$ &
$13.01\pm0.04$ &
$33.68^{+0.73}_{-0.70}$ &
$33.68^{+0.73}_{-0.70}$ \\

$\theta_{23}(^\circ)$ &
$2.401^{+0.046}_{-0.040 }$ &
$43.3^{+1.0}_{-0.8}$ &
$47.9^{+0.7}_{-0.9}$ \\

$\theta_{13}(^\circ)$ &
$0.216\pm0.005$ &
$8.56 \pm 0.11$ &
$8.59\pm 0.11$
\end{tabular}
\caption{Best-fit values and $1\sigma$ uncertainties for the mixing angles
and the $CP$-violating phase used in our analysis, all in degrees.
The CKM inputs are from the PDG global fit~\cite{ParticleDataGroup:2026mpi}.
The PMNS inputs for normal ordering (NO) and inverted ordering (IO) are
from the NuFIT~6.0 IC24 fit with Super-Kamiokande atmospheric
data~\cite{Esteban:2024eli}.}
\label{tab:mixinginputs}
\end{ruledtabular}
\end{table}

The charged-current interaction in the fermion mass basis is
\begin{equation}
H_I(x)=\frac{g}{\sqrt{2}}
\sum_{i,j}
\left[
U_{ij}\,
\bar f_i(x)\gamma^\mu P_L f'_j(x)W_\mu^\pm(x)
+\mathrm{h.c.}
\right]\,,
\label{eq:HI}
\end{equation}
where $P_L=(1-\gamma^5)/2$. Here $(f_i,f'_j)$ denote
up- and down-type quarks in the quark sector, and charged
leptons and neutrinos in the lepton sector. The upper and
lower signs, $W^{\pm}$, correspond to the quark and lepton sectors,
respectively, with $U$ denoting the CKM or PMNS matrices in the usual convention.
The experimental values of the corresponding mixing angles
and $CP$-violating phases used in our analysis are given
in Table~\ref{tab:mixinginputs}.

\begin{figure}[tbp!]
\centering
\begin{tikzpicture}
\begin{feynman}
  \vertex (a);
  \vertex [right=2cm of a] (b);
  \vertex [above left=1.2cm and 1.2cm of a] (i1) {\(W^+_\mu\)};
  \vertex [below left=1.2cm and 1.2cm of a] (i2) {\(d\)};
  \vertex [above right=1.2cm and 1.2cm of b] (f1) {\(W^+_\nu\)};
  \vertex [below right=1.2cm and 1.2cm of b] (f2) {\(s\)};

  \diagram* {
    (i1) -- [boson] (a) -- [anti fermion] (i2),
    (a) -- [fermion, edge label = {$u,c,t$}] (b),
    (f1) -- [boson] (b) -- [fermion] (f2),
  };
\end{feynman}
\end{tikzpicture}

    \caption[FCCC]{An example of a flavor-changing charged current (s-channel) process considered in this work.}
    \label{fig:FCCC}
\end{figure}
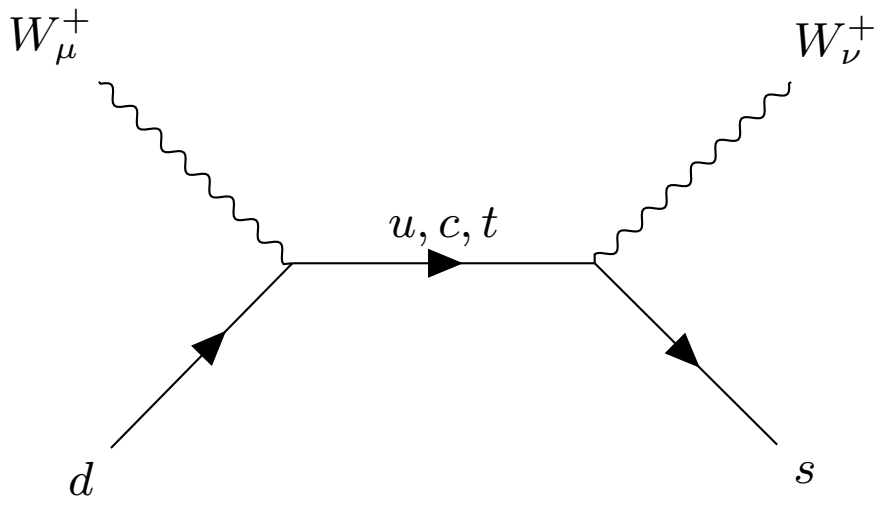

We consider the flavor-changing process illustrated in Fig.~\ref{fig:FCCC}, in which a transition from an initial mass eigenstate $i$ to a final mass eigenstate $f$ proceeds through an intermediate mass eigenstate $j$.  In practice, we shall concentrate on computing the magic of the
quantum mechanical state that encapsulates the flavor properties of this transition. 
For $i\neq f$, we define
\begin{equation}
z_j = r_je^{i\phi_j} \equiv
\frac{U_{jf}^{*}U_{ji}}{\sqrt{\mathcal N_{if}}}\,,
\qquad
\mathcal N_{if} = \sum_{j=1}^{3}|U_{jf}^{*}U_{ji}|^2 \,,
\label{eq:app-zj}
\end{equation}
so that the normalized state may be written as
\begin{equation}
\ket{\psi}_{i\leftrightarrow f} =\sum_{j=1}^{3}z_j\ket{F_j}\,,
\qquad
\sum_{j=1}^{3}|z_j|^2=\sum_{j=1}^{3}r_j^2=1\,,
\label{eq:app-path-state}
\end{equation}
where the $\ket{F_j}$ form an orthonormal basis labeling the three mass eigenstates 
associated with the intermediate propagators governing this transition. Eq.~(\ref{eq:app-zj}) is written for transitions between down-type quarks
(neutrinos), with up-type quarks (charged leptons) as intermediate states,
as in Fig.~\ref{fig:FCCC}. For transitions between up-type quarks
(charged leptons) the roles of rows and columns are interchanged,
$U^*_{jf}U_{ji} \to U^*_{fj}U_{ij}$, and all expressions below hold with
this replacement. 
The $z_j$ are unchanged by rephasing of the intermediate fields and
acquire only a common phase under rephasing of the external ones, so  $\ket{\psi}_{i\leftrightarrow f}$ is rephasing invariant
as a ray.

 While the state in Eq.~(\ref{eq:app-path-state}) never appears as an asymptotic final state, it can be put in formal correspondence with the flavor transition amplitude, as described in Appendix~\ref{app:path-amp}.  
We shall denote these states as \emph{path-states} and calculate the associated magic quantity, $M_2\!\left(\ket{\psi}_{i\leftrightarrow f}\right)$.

\subsection{Geometric Interpretation of $M_2\!\left(\ket{\psi}_{i\leftrightarrow f}\right)$}

\begin{figure}[t]
    \centering
\includegraphics[width=\columnwidth, trim=30pt 25pt 10pt 15pt, 
    clip]{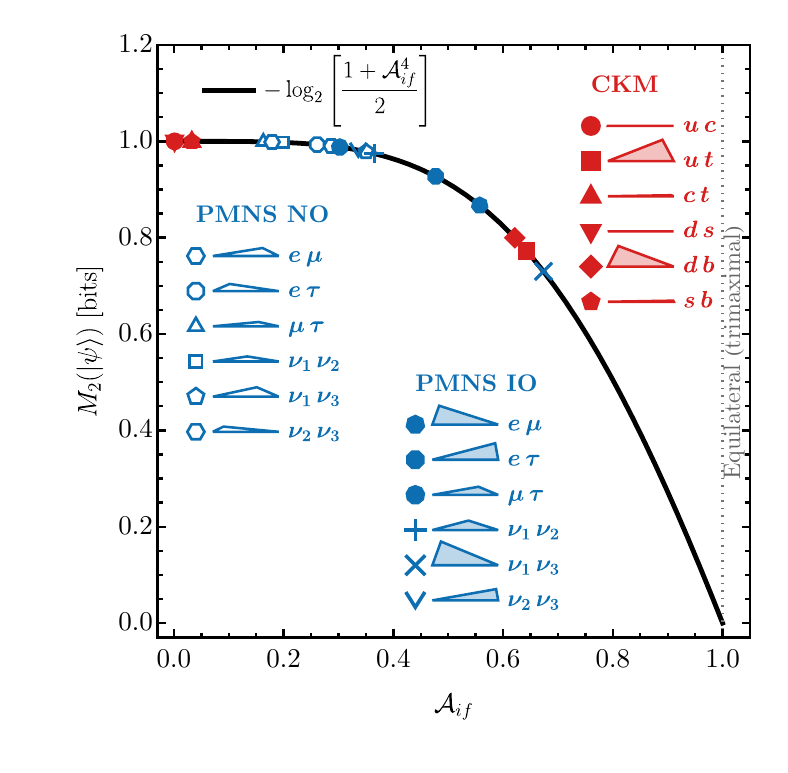}
    \caption{$M_2$ as a function of the normalized unitarity-triangle area $\mathcal A_{if}$, Eq.~\eqref{eq:normalized-area}. The markers indicate the six CKM and PMNS path states evaluated at the experimentally measured central values in Table~\ref{tab:mixinginputs}, with the PMNS results shown for both normal (NO) and inverted (IO) mass ordering. The corresponding normalized unitarity triangles are shown in the legends; their shapes preserve the relative side lengths and angles.}
    \label{fig:M2-area}
\end{figure}

For $i\neq f$, unitarity of $U$ implies
\begin{equation}
\sum_{j=1}^{3}U_{jf}^{*}U_{ji}=0\, , \label{eq:unitarity-triangle}
\end{equation}
so that the three complex coefficients defining $\ket{\psi}_{i\leftrightarrow f}$ form the sides of a unitarity triangle in the complex plane with $z_1+z_2+z_3=0$. The geometry of the corresponding unitarity triangle is therefore directly encoded in the path-state wave function.

Since the path-state coefficients $z_j$ are normalized by $\sqrt{\mathcal N_{if}}$, 
the area $A_\psi$ of the corresponding normalized triangle is related to the area of the conventional unitarity triangle by
\begin{equation}
A_\psi=\frac{|J|}{2\mathcal N_{if}}\, ,
\label{eq:path-triangle-area}
\end{equation} 
where $J$~\cite{Jarlskog:1985ht} is the  familiar $CP$-odd Jarlskog invariant. 
For the normalized path states, $\sum_j |z_j|^2=1$, the maximum possible area is attained by an equilateral triangle and is
\begin{equation}
A_{\rm max}=\frac{1}{4\sqrt{3}}\, . \label{eq:max-triangle-area}
\end{equation}
We therefore define the normalized triangle area
\begin{equation}
\mathcal A_{if} \equiv \frac{A_\psi}{A_{\rm max}} = 4\sqrt{3}\,A_\psi= \frac{2\sqrt{3}|J|}{\mathcal N_{if}}\, ,\quad 0\leq\mathcal A_{if}\leq1\, .
\label{eq:normalized-area}
\end{equation}
In particular, for a triangle with height $h$, and longest side $L$, we have the constraint,
\[
\frac{\sqrt{3}\,\mathcal A_{if}}
{2\left(1+\sqrt{1-\mathcal A_{if}^{\,2}}\right)}
\;\leq\;
\frac{h}{L}
\;\leq\;
\frac{\sqrt{3}\,\mathcal A_{if}}
{2+\sqrt{1-\mathcal A_{if}^{\,2}}}\,.
\]
Thus $\mathcal A_{if}$ directly characterizes the flatness of a given triangle.

As shown in Appendix~\ref{app:M2-geometry}, the path-state magic is determined entirely by this normalized area,
\begin{equation}
\begin{aligned}
M_2\!\left(\ket{\psi}_{i\leftrightarrow f}\right)
&=-\log_2\!\left[\frac{1+\mathcal A_{if}^{\,4}}{2}\right]\, \\
&=-\log_2\!\left[\frac12+72\,\frac{J^4}{\mathcal N_{if}^{\,4}}\right]\,.
\end{aligned}
\label{eq:M2-area}
\end{equation}
Minimizing the path-state magic is therefore equivalent to maximizing the normalized area. An equilateral triangle, $\mathcal A_{if}=1$, gives $M_2=0$, while a collapsed triangle, $\mathcal A_{if}=0$, gives $M_2=1$. Fig.~\ref{fig:M2-area} shows this relation together with the CKM and PMNS triangles evaluated at the central values in Table~\ref{tab:mixinginputs}.

Further, from Eq.~\eqref{eq:M2-area} we see that while magic is $CP$-even, it is sensitive to the magnitude of
the normalized $CP$-violating interference for each triangle. In fact, as shown in Appendix~\ref{app:AifCP}, $\mathcal{A}_{if}$ quantifies the maximal \(CP\) violation possible in the \(i\to f\) transition, normalized to its maximal rate. 

Maximizing the normalized area balances the fractional variation of the $CP$-violating area scale against that of the corresponding $CP$-even norm. This can be seen as follows. For a given triangle $p$, let $q$ parameterize a smooth trajectory through the space of unitary mixing matrices. Away from $J=0$ and vanishing path norms,
\begin{equation}
\frac{d\ln\mathcal A_p}{dq}\Bigg|_{\mathrm{max}}
=\frac{d\ln|J|}{dq}-\frac{d\ln\mathcal N_p}{dq}=0\,.
\label{eq:area-response-balance}
\end{equation}
All six of the triangles arise from the same mixing matrix, so their shapes cannot be optimized independently. To characterize their combined preference while treating all six channels on equal footing, we consider the collective average magic,
\begin{equation}
\langle M_2 \rangle =\frac{1}{6}M_{2,\mathrm{tot}}\equiv \frac{1}{6}\sum_{p=1}^{6}M_{2,p}
=\frac{1}{6}M_2\!\left(\bigotimes_{p=1}^{6}\ket{\psi_p}\right)\,.
\label{eq:collective-magic}
\end{equation}
The last equality follows from the additivity of stabilizer R\'enyi entropy under tensor products~\cite{Leone:2021rzd}. 

Minimizing this collective magic extends the balance of the $CP$-odd and even invariants across the full set,
\begin{equation}
\begin{aligned}
\frac{dM_{2,\mathrm{tot}}}{dq}
&=-4\sum_p w_p
\left(\frac{d\log_2|J|}{dq}-\frac{d\log_2\mathcal N_p}{dq}\right)\,,\\
w_p&\equiv\frac{\mathcal A_p^4}{1+\mathcal A_p^4}\,.
\end{aligned}
\label{eq:collective-area-response}
\end{equation}
For comparable fractional changes of area, nearly collapsed triangles contribute little because $w_p\simeq\mathcal A_p^4$. The relative influence of each channel consequently follows from its geometry and its response along the chosen trajectory. 

\begin{figure}[tb]
    \centering
    \includegraphics[width=0.9\columnwidth]{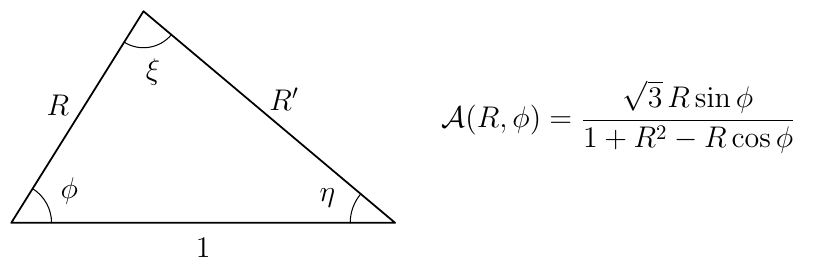}
    \caption{Triangle geometry used in the normalized-area
    analysis. The sides $1$, $R$, and $R'$ are opposite
    $\xi$, $\eta$, and $\phi$, respectively. The side
    labels remain fixed as the shape varies and do not
    imply an ordering of the side lengths.}
    \label{fig:triangle-geometry}
\end{figure}

The geometric meaning of the optimization can also be stated directly in terms of a triangle's sides and angles, which we illustrate for clarity in 
Fig.~\ref{fig:triangle-geometry}. Without loss of generality, we can normalize a side length to 1. The angle between the unit side and the side with length $R$ is $\phi$. The apex angle $\xi$ is opposite the unit side, and the last remaining side and angle are $R'$ and $\eta$, respectively.
The normalized area, defined in Eq.~\eqref{eq:normalized-area}, is
\begin{equation}
\begin{aligned}
\mathcal A(R,\phi)
&=\frac{2\sqrt{3}|J|}{\mathcal N}
 =\frac{2\sqrt{3}\,R\sin\phi}{1+R^2+R'^2}\, \\
&=\frac{\sqrt{3}\,R\sin\phi}{1+R^2-R\cos\phi}\, .
\end{aligned}
\label{eq:area-ratio-angle}
\end{equation}
The pair $(R,\phi)$ specifies the triangle's shape independently
of its overall scale. The side labels remain fixed, so $R$
need not remain the shortest-to-longest side ratio as the
shape changes.

 The normalized area depends therefore on two quantities: $R$, which primarily contains information about the hierarchies of the CKM or PMNS matrix elements with minimal dependence on the $CP$ phase, and $\phi$, which is directly related to $CP$-violating phases as well as to scale hierarchies. For fixed $R$, the area $\mathcal A(R,\phi)$ vanishes at the $CP$-conserving cases, $\phi=\{0, \pi\}$, and has a maximum at an intermediate value $\phi_*$, at which magic is minimized,
\begin{align}
& \qquad \qquad \cos\phi_* = \frac{R}{1+R^2}\,, \nonumber \\
&\tan\eta_* =R\sqrt{1+R^2+R^4}\,, \quad
\tan{\xi_*}=
\frac{\sqrt{1+R^2+R^4}}{R^3} \nonumber\, , \\
 &\qquad\qquad 
\max_\phi\mathcal A \big{|}_R
=\frac{\sqrt3\,R}{\sqrt{1+R^2+R^4}}\, .
\label{eq:area-fixed-ratio}
\end{align}
For small $R$, $\phi_*\sim \pi/2-R$, $\xi_*\sim \pi/2-R^3$ and $\eta_*\sim R$.  Although the unnormalized area~($|J|/2$) at fixed $R$ is largest at $\phi=\pi/2$~(numerator of Eq.~\eqref{eq:area-ratio-angle}), the normalized optimum occurs at a smaller angle because $R'$, and hence, the sum of squared sides~($\mathcal{N}$), also changes. 

Looking instead at the dependence on $R$, from Eq.~\eqref{eq:area-ratio-angle}, we see that $\mathcal A(R,\phi) = \mathcal A(R^{-1},\phi)$, and vanishes at $R\to \{0,\infty\}$, which correspond to the $CP$ conserving limits in which the normalized triangle collapses and \(J\to0\). 

At fixed $\phi$, the normalized area is thus maximal when
\begin{equation}
R_*=1\, ,
~\quad
R'_*=2 \sin{\frac{\phi}{2}}\,,
~\quad
\max_R\mathcal A\big{|}_\phi
=\frac{\sqrt3\,\sin\phi}{2-\cos\phi}\,.
\label{eq:area-fixed-angle}
\end{equation}
The optimization always pushes towards equal sides, so it cannot by itself account for the hierarchies of the CKM and PMNS matrix elements. 
For example, fixing a small angle opposite the shortest side favors equality of the two longer sides for magic minimization, a pattern approximately realized in most relevant unitarity triangles. 

However, in both cases, these preferences do not explain the smallness of the side ratio or the small angle.
Clearly, if both $R$ and $\phi$ are free, the common optimum occurs when all six triangles are equilateral, namely $|U_{ij}|^2$=1/3, $R=1$ and $\phi=\pi/3$. 
Hence, the evident hierarchies in the small angles and ratios of the CKM and PMNS matrices should presumably be fixed by the physics controlling the mechanism of mass generation, 
and must therefore be provided as an input for the magic analysis. We provide a more detailed discussion of these questions in the following sections.

\subsection{\textbf{\textit{CP}}-Violating Phase {\boldmath$\delta_{\rm CP}$}}
\label{subsec:deltaCP}

\begin{figure*}[t]
    \centering
    \begin{minipage}[t]{0.48\textwidth}
        \centering
        \text{(a) Quarks}\par
        \vspace{2mm}
        \includegraphics[width=\linewidth]{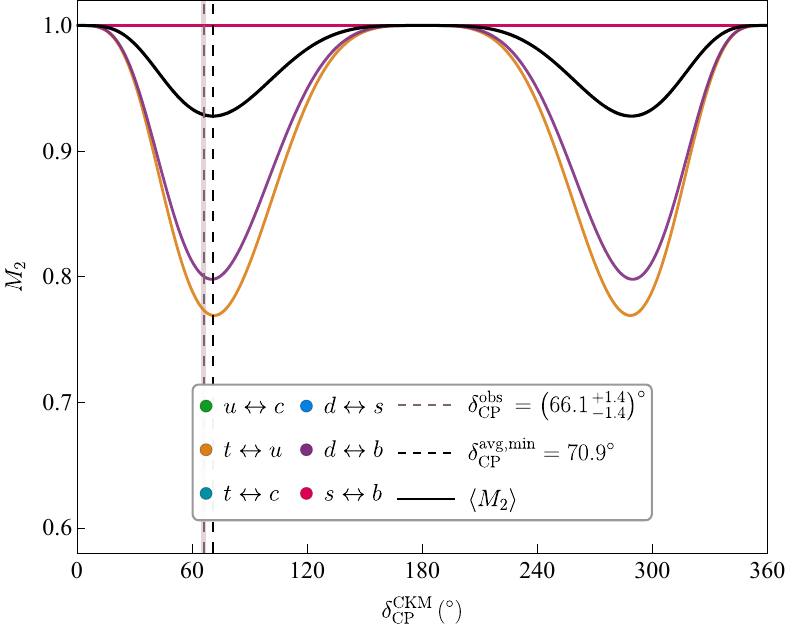}
    \end{minipage}
    \hfill
    \begin{minipage}[t]{0.48\textwidth}
        \centering
        \text{(b) Leptons}\par
        \vspace{2mm}
        \includegraphics[width=\linewidth]{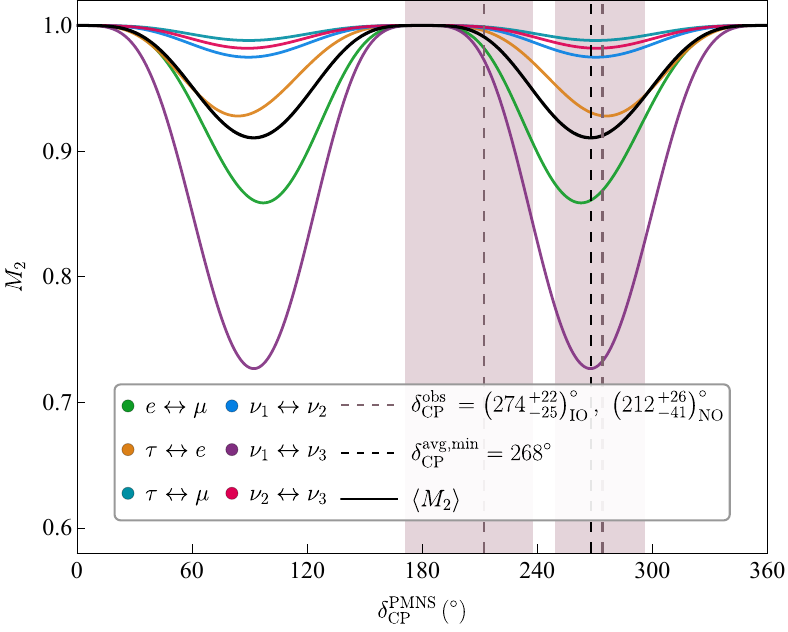}
    \end{minipage}
    \caption{ 
    Magic of the $i\leftrightarrow f$ transition-amplitude path states as a function of $\delta_{\rm CP}$, Eq.~\eqref{eq:M2-area}. The left panel shows $M_2$ for the six off-diagonal quark transitions, while the right panel shows the corresponding lepton transitions for IO (NO gives very similar results). The mixing angles are held fixed at their experimental central values listed in Table~\ref{tab:mixinginputs}. The experimental values of $\delta_{\rm CP}$ and their allowed $1$$\sigma$ ranges are indicated by vertical lines and shaded bands; the lepton panel includes the experimental bands for both orderings. The black curve corresponds to the average of the six other curves, $\langle M_2 \rangle$, Eq.~\eqref{eq:collective-magic}, and the black dashed line marks the minimum of $\langle M_2 \rangle$ in the interval containing the experimental best-fit phase, labelled $\delta_{\rm CP}^{\rm avg,min}$ in the plotted legends. Due to the scale of the CKM panel, the four nearly flat curves overlap close to $M_2=1$, while two curves exhibit pronounced minima. }
    \label{fig:virtualdcp}
\end{figure*}

We first consider the dependence of the path-state magic on the $CP$-violating phase $\delta_{\rm CP}$ in the standard PDG parametrization, holding the three mixing angles fixed at their experimental central values. Since $J\propto\sin\delta_{\rm CP}$, the unitarity triangles collapse at the $CP$-conserving points $\delta_{\rm CP}=\{0,\pi\}$ (and $2\pi$); the path states attain their maximum magic in the absence of $CP$-violation.
The dependence on $\delta_{\rm CP}$ is also symmetric about $\pi$. Under $\delta_{\rm CP}\rightarrow2\pi-\delta_{\rm CP}$, the mixing matrix is complex conjugated, so that $J\rightarrow-J$, while $\mathcal N_{if}$ is unchanged. Consequently, each minimum in the interval $0<\delta_{\rm CP}<\pi$ has a degenerate reflected minimum in $\pi<\delta_{\rm CP}<2\pi$.

Fig.~\ref{fig:virtualdcp} shows the dependence of $M_2\!\left(\ket{\psi}_{i\leftrightarrow f}\right)$ on $\delta_{\rm CP}$ for the quark and lepton path states, using the mixing angles in Table~\ref{tab:mixinginputs}. Each curve corresponds to a different flavor transition; the PMNS curves are shown for inverted ordering. We also show the collective average magic, defined in Eq.~\eqref{eq:collective-magic}, with the black curve. Away from the $CP$-conserving points, the normalized triangle areas increase, and the magic decreases. The pronounced minima of the different path states exhibit a striking alignment. In the CKM case, they lie near the experimentally measured value of $\delta_{\rm CP}$, while the PMNS minima cluster near maximal $CP$ violation and the currently measured central value for inverted ordering~(IO).

The physical significance of these minima depends on the constraints imposed during the scan. Although magic itself is invariant under fermion field rephasings, its minimum corresponds to particular triangle configurations depending on which mixing quantities are held fixed. Expressing these inputs in invariant terms makes the assumed mixing-strength constraints explicit and provides a common framework for interpreting the CKM and PMNS results. In the PDG convention, fixing the three mixing angles is equivalent to fixing the matrix-element magnitudes $|U_{12}|=s_{12}c_{13}$, $|U_{23}|=s_{23}c_{13}$, and $|U_{13}|=s_{13}$. Hence fixing these three moduli defines the $\delta_{\rm CP}$ phase scan independently of parametrization and explores the remaining degree of freedom while preserving these three strength inputs. For each channel, the magic minimum maximizes $|J|/\mathcal N_{if}$, through the balance between $J$ and $\mathcal N_{if}$ described in Eq.~\eqref{eq:area-response-balance}.

The different behavior of the individual magic curves follows directly from the geometry of the corresponding unitarity triangles. In the hierarchical CKM matrix, the $db$ and $ut$ triangles show the largest variation, while the other four triangles are nearly flat and remain close to $M_2=1$. In the PMNS case, where only one mixing angle is small, the triangles are less hierarchical and more channels show appreciable variation. (See also Fig.~\ref{fig:M2-area}.)

The CKM scan admits a particularly simple geometric interpretation. As $\delta_{\rm CP}$ varies at fixed mixing angles, the $db$ triangle side $|V_{ud}V_{ub}|$ remains fixed, while $|V_{cd}V_{cb}|$ changes only weakly. The scan therefore mainly varies their included interior angle, the rephasing-invariant angle $\gamma\simeq\delta_{\rm CP}$ 
for the hierarchical CKM matrix.
Thus, the $\delta_{\rm CP}$ scan approximately realizes a variation of $\gamma$ at fixed side ratio, allowing the fixed-ratio area maximum,  Eq.~\eqref{eq:area-fixed-ratio}, to explain the location of the $db$ magic minimum. The corresponding normalized area is
\begin{equation}
\mathcal A_{db}=\mathcal A(R_{db},\gamma)\,,
\qquad
R_{db}\equiv\frac{|V_{ud}V_{ub}|}{|V_{cd}V_{cb}|}\,.
\label{eq:Adb}
\end{equation}
For the CKM matrix, $R_{db}\simeq s_{13}c_{12}/(s_{23}s_{12})\simeq0.39$, giving 
$\gamma_*\simeq70^\circ$. The corresponding apex angle,
\begin{equation}
\tan\alpha_*=\frac{\sin\gamma_*}{R_{db}-\cos\gamma_*} = \frac{\sqrt{1+R_{db}^2+R_{db}^4}}{R_{db}^3}
\end{equation}
is then 
\begin{equation}
    \alpha_* \simeq \frac{\pi}{2} - R_{db}^3 \simeq 87^\circ .
\end{equation}
    
This is close to the directly measured value of this quantity~\cite{ParticleDataGroup:2026mpi}~\footnote{Recently in Ref.~\cite{Zlebcik:2026cuk} it has been argued that due to an error made in the helicity convention, the direct determination should shift to a value $\alpha= (87^{ +11.8}_{-4.7})^\circ$.}, $\alpha = (84.1^{+3.7}_{-3.0})^\circ$, and to the implied best fit value, $\alpha = (91\pm 1.6)^\circ$, although it remains about $2.5\sigma$ away from the latter due to the small errors in the fit. Future determinations of the flavor observables at LHCb and Belle II will shed further light on this quantity~\cite{LHCb:2018roe,Vagnoni:2025qfv,Belle-II:2018jsg,Belle-II:2022cgf}.

Thus, the CKM magic minimum reflects the near-right-angled geometry of the $db$ unitarity triangle. The same interpretation applies to the $ut$ triangle, which shares the angle $\alpha$ with the $db$ triangle. Its analogous side ratio is $R_{ut}=|V_{ub}V_{tb}|/|V_{us}V_{ts}|\simeq R_{db}$. Their similar shapes therefore lead to nearby preferred values of the $CP$-violating phase and a common near-right angle. The value of $\delta_{\rm CP}$ that minimizes magic in this case is, however, slightly larger than in the $db$ triangle case, leading to a minimum of the average magic at
$\delta_{\rm CP}^{\rm avg, min} =70.9^\circ$, that is 3.4$\sigma$ away from the current value coming from the global fit, $(66.1\pm 1.4)^\circ$.

Regarding the $\alpha_*$ value, a nearly right CKM unitarity triangle has emerged from independent considerations involving quark-mass textures and maximal-$CP$ constructions~\cite{Fritzsch:1995nx}, quark-mixing phase sum rules~\cite{Antusch:2009hq}, flavor-permutation symmetry~\cite{Harrison:2009bb}, and discrete flavor symmetries with spontaneous $CP$ violation~\cite{Antusch:2011sx}. More recently, sparse Yukawa textures with a single rephasing-invariant phase were shown to generate a ``Yukawa triangle" whose simple geometry can map directly onto the observed CKM unitarity triangle, linking the near-right-angled structure to spontaneous $CP$ violation and discrete flavor symmetries~\cite{Arkani-Hamed:2026uos}. More generally, invariant extremization principles for flavor mixing have also been explored~\cite{Harrison:2005dj, He:2015xha}, while recent work has again identified mass-matrix symmetries associated with the observed near-right-angled unitarity-triangle geometry~\cite{Harrison:2025rkp}. In contrast, we are not aware of previous work in which the physical $CP$ phase is associated specifically with extremization of the normalized unitarity-triangle area \(2\sqrt3|J|/\mathcal{N}_{if}\).

For PMNS, the two sizable mixing angles and smaller $\theta_{13}$ give a different dependence of the normalized areas on $\delta_{\rm CP}$. Varying $\delta_{\rm CP}$ at fixed mixing angles changes both the side ratios $R$ and the included angles $\phi$ of the unitarity triangles. The normalized area is therefore maximized along the trajectory allowed by these fixed mixing strengths, rather than by varying either geometric quantity independently. At leading order in $\sin\theta_{13}$, the triangle norms are independent of the phase, so that
\begin{equation}
\frac{|J|}{\mathcal N_{if}}
\propto \sin\theta_{13}|\sin\delta_{\rm CP}|\, .
\end{equation}
The normalized areas therefore reach their maxima near $\delta_{\rm CP}=90^\circ$ and $270^\circ$, explaining the clustering of the PMNS magic minima near maximal $CP$ violation. The residual phase dependence of the norms shifts the individual minima away from these limiting values. Consistent with our results, a related analysis~\cite{He:2015xha} found that the common unnormalized triangle area $|J|/2$ peaks at a maximally $CP$-violating phase when only the electron-row moduli $|U_{ei}|$ are held fixed. At this maximum, $\theta_{23}=45^\circ$ and the three neutrino unitarity
triangles are isosceles.

Within these fixed-strength scans, magic minimization favors a near-maximal $CP$-violating phase for either ordering. As noted earlier, for the best-fit mixing angles used here, the magic minimum near
$\delta_{\rm CP} = 270^\circ$ agrees more closely with the central value for IO,
$\left(274^{+22}_{-25}\right)^\circ$, than with that for NO,
$\left(212^{+26}_{-41}\right)^\circ$, from which it is about $2\sigma$ away. The
sensitivity of the global fit to $\delta_{\rm CP}$ comes mainly from the
T2K~\cite{T2K:2023,T2K:2026Gd} and NOvA~\cite{NOvA:2025} appearance data. T2K alone prefers a nearly
maximal phase
for both mass orderings.  NOvA instead has a preference towards maximal $CP$-violation phase in the IO case, while $CP$ conservation is preferred for NO. Thus the displacement of the best NO fit from close to maximal $CP$-violation near 
the magic minimum 
is due to the tension in the results from the T2K and NOvA experiments rather than to a uniform preference for $CP$ conservation across all the experiments. More precise measurements at DUNE and Hyper-Kamiokande will probe our prediction for near-maximal $CP$-violation in the future~\cite{Hyper-Kamiokande:2025fci, DUNE:2024wvj}. 

In summary, the very different CKM and PMNS mixing patterns translate the maximization of the normalized unitarity triangle area into two distinct geometric features: nearly right-angled $ut$ and $db$ triangles in the quark sector and a near-maximal $CP$-violating phase in the lepton sector.

\subsection{Mixing Angles}
\label{sec:mixingangles}

Whereas the $\delta_{\rm CP}$ scan holds the mixing strengths fixed, varying the mixing angles can alter the observed CKM and PMNS matrix element hierarchies. This is most straightforward to see in the PDG parametrization.

First consider the CKM, varying one $\theta_{ij}$ while holding the other two angles and $\delta_{\rm CP}$ fixed, which, as mentioned above, keeps the included angle $\gamma$ approximately constant. As discussed previously, the $ut$ and $db$ triangles are the dominant contributors to the variation when minimizing magic. Their leading common side ratio is
\begin{equation}
R_{ut} \simeq R_{db}\simeq\frac{s_{13}}{s_{12}s_{23}}\, .
\label{eq:CKM-common-ratio}
\end{equation}
As the mixing angles are varied, this ratio can move from its measured value $R_{db}\sim 0.4$ toward the fixed-angle area maximum at $R_{db}=1$, where the two sides enclosing $\gamma$ have equal length as in Eq.~\eqref{eq:area-fixed-angle}. This corresponds approximately to increasing $\theta_{13}$ to $2.5$ times its measured value, or reducing either $\theta_{12}$ or $\theta_{23}$ from their measured values by approximately the same factor.

Similar conclusions can be drawn for the lepton sector, although its larger mixing angles require retaining the nonlinear dependence of the triangle geometry on the PMNS parameters. The mixing angles that minimize magic consequently lie significantly farther from their measured values in the PMNS scans.
This is in part also due to the fact that, for instance, $R_{e\tau} \simeq 0.3$ for IO, implying a larger correction factor to reach $R_{e\tau} =1$. 

For reference, in Figs.~\ref{fig:CKM1223}~--~\ref{fig:CKMPMNS13} of Appendix~\ref{app:extrafigures} we show magic as a function of each mixing angle while keeping the other two angles and the $CP$-violating phase fixed at their measured central values for both CKM and PMNS. The aforementioned displacements towards an equilateral triangle 
illustrate how varying the mixing angles can lower magic by relaxing the CKM and PMNS hierarchies, inconsistent with experimental observations.

\subsection{Hierarchy-Phase Invariants}
\label{sec:physphase}

In the preceding sections we have argued that the observed mixing hierarchies must be supplied as inputs to the magic analysis. We now express these inputs through invariant triangle geometry to test how the preferred minimum depends on the way the hierarchy is specified.  

\subsubsection{Invariant Inputs}

In the PDG parametrization, the mixing information is encoded in the mixing angles $\theta_{ij}$ and the $CP$-violating phase $\delta_{\rm CP}$. The same physical information can also be described by four independent moduli, $|U_{ij}|$~(although the sign of $J$ is undetermined). We describe the three mixing strengths by $(u,v,\kappa)$, defined through such invariant magnitudes:
\begin{equation}
\begin{aligned}
u&=\frac{|U_{12}|^2}{1-|U_{13}|^2}\,,\qquad
v=\frac{|U_{23}|^2}{1-|U_{13}|^2}\,,\\
\kappa&=\frac{|U_{13}|}{\sqrt{u(1-u)v(1-v)}}\,,
\end{aligned}
\label{eq:hierarchy-lambdas}
\end{equation}
to characterize their relative scaling behavior. In the standard PDG parametrization, $u=s_{12}^2$, $v=s_{23}^2$,
and $\kappa=s_{13}/(s_{12}c_{12}s_{23}c_{23})$, so the 
$\delta_{\rm CP}$ scan of Sec.~\ref{subsec:deltaCP} holds all three strengths fixed. The complete mixing matrix in terms of these scaling parameters is provided in Eq.~\eqref{eq:hierarchy-strength-moduli-matrix} for reference.

In both the quark and lepton mixing matrices, the smallest mixing element is $U_{13}$: $V_{ub}$ for quarks and $U_{e3}$ for leptons. Its magnitude is
\begin{equation}
|U_{13}|=\kappa\sqrt{u(1-u)v(1-v)}\,.
\label{eq:hierarchy-third-strength}
\end{equation}
CKM realizes this suppression through $v\ll u\ll1$, with $u\simeq0.051$, $v\simeq1.8\times10^{-3}$, and $\kappa\simeq0.41$. For PMNS, $u\simeq0.31$ and $v\simeq0.47$ (NO) or $0.55$ (IO), while $\kappa\simeq0.65$. These give $|V_{ub}|\simeq0.004$ and $|U_{e3}|\simeq0.15$.

In Ref.~\cite{Harrison:2009bz} it has been shown that the angles of the unitarity triangles provide an alternative, basis- and phase-convention-independent way to package the information contained in the moduli. The six triangles are not independent: every angle of a triangle in the down-sector is also an angle of a triangle in the up-sector. 
We define the matrix $\Phi$ such that each element $\Phi_{c k}$  defines the interior angle  between $-V_{a i} V_{a j}^*$ and $V_{b i} V^*_{b j}$ in the $ij$ triangle, which is the same as the angle between $-V_{a i}V_{b i}^*$ and $V_{a j} V_{b j}^*$ in the $a b$ triangle, where $a, b,c$ and $i,j,k$ denote indices in the up and down sectors, respectively, with $ a\neq b \neq c$ and 
$i\neq j\neq k$.
Each row and each column then contains the three angles of one triangle and adds up to
$180^\circ$. In the CKM case, the $\Phi$ matrix elements, extracted from the input given in Table~\ref{tab:mixinginputs}, are
\begin{equation}
\begin{array}{r@{\;\;}r@{\;}c@{}ccc@{}c@{\,}l}
 & & & sb & db & ds & & \\
 & & & \downarrow & \downarrow & \downarrow & & \\
 & ct \to & & 1.08^\circ & 22.93^\circ & 155.99^\circ & & \\
\Phi_{\rm CKM} = & ut \to & \PhiL & 65.02^\circ & 91.00^\circ & 23.98^\circ & \PhiR & . \\
 & uc \to & & 113.90^\circ & 66.06^\circ & 0.038^\circ & &
\end{array}
\end{equation}
The labels above the columns and to the left of the rows show to which CKM triangle the corresponding three angles belong. 
For example, in the second column the angles are $\beta$, $\alpha$ and $\gamma$, corresponding to the $db$ triangle.

Applying the same construction to the PMNS inputs in Table~\ref{tab:mixinginputs} gives the angle matrices for IO and NO, 
\begin{equation}
\begin{array}{r@{\;\;}r@{\;}c@{}ccc@{}c@{\,}l}
 & & & \nu_2\nu_3 & \nu_1\nu_3 & \nu_1\nu_2 & & \\
 & & & \downarrow & \downarrow & \downarrow & & \\
 & \mu\tau \to & & 11.4^\circ & 25.3^\circ & 143.3^\circ & & \\
\Phi^{\rm IO}_{\rm PMNS} = & e\tau \to & \PhiL & 80.9^\circ & 82.4^\circ & 16.7^\circ & \PhiR & , \\
 & e\mu \to & & 87.7^\circ & 72.3^\circ & 20.0^\circ & &
\end{array}
\end{equation}

\begin{equation}
\begin{array}{r@{\;\;}r@{\;}c@{}ccc@{}c@{\,}l}
 & & & \nu_2\nu_3 & \nu_1\nu_3 & \nu_1\nu_2 & & \\
 & & & \downarrow & \downarrow & \downarrow & & \\
 & \mu\tau \to & & 6.1^\circ & 13.7^\circ & 160.2^\circ & & \\
~~~\Phi^{\rm NO}_{\rm PMNS} = & e\tau \to & \PhiL & 144.5^\circ & 26.0^\circ & 9.5^\circ & \PhiR & , \\
 & e\mu \to & & 29.4^\circ & 140.3^\circ & 10.4^\circ & &
\end{array}
\end{equation}
respectively.

Given these angles, we want to follow how all the triangles change shape as the phase varies with three hierarchy inputs kept fixed. To do so, we first note that for all three of the CKM and PMNS matrices shown above, the smallest angle in each of the six unitarity triangles is one of four angles, which we denote by $x,y,z,$ and $w$.  Since $w=x+y-z$,  we write $\Phi$ in terms of the four independent angles $x$, $y$, $z$, and $\gamma=\phi_{32}$ as
\begin{align}
\Phi\equiv  \begin{pmatrix}
& x & y & \pi-x-y   \\
 & \gamma-x+z & \hspace{10pt}\pi-y-\gamma\hspace{10pt} & w  \\
 & \pi-\gamma-z & \gamma & z   \\
\end{pmatrix}\, ,
\end{align}
 where, for example, $y = \beta$ and $\alpha = \pi-y-\gamma$ for the CKM.

For CKM, the short sides opposite $x$, $y$, $z$, and $w$ in the $sb$, $db$, $uc$, and $ut$ triangles, respectively, each contain $V_{ub}$. For PMNS, the corresponding sides in the $\nu_2\nu_3$, $\nu_1\nu_3$, $e\mu$, and $e\tau$ triangles each contain $U_{e3}$. Writing the mixing-matrix elements for the CKM explicitly, we obtain
\begin{align}
R_X&=\frac{|V_{us}V_{ub}|}{|V_{ts}V_{tb}|}
    =\frac{\sin x}{\sin(\gamma+z)}\sim \kappa u\,,\nonumber\\
R_Y&=\frac{|V_{ud}V_{ub}|}{|V_{cd}V_{cb}|}
    =\frac{\sin y}{\sin(\gamma+y)} \sim \kappa (1-u)\,,\nonumber\\
R_Z&=\frac{|V_{ub}V_{cb}|}{|V_{ud}V_{cd}|}
    =\frac{\sin z}{\sin(\gamma+z)} \sim \kappa v\,,\nonumber\\
R_W&=\frac{|V_{ub}V_{tb}|}{|V_{us}V_{ts}|}
    =\frac{\sin w}{\sin(\gamma+y)} \sim \kappa (1-v)\, ,
\label{eq:hierarchy-labelled-ratios}
\end{align}
where the angular expressions and the leading scalings in $(u,v,\kappa)$ apply to both sectors. 

We pair each small angle
with its corresponding side ratio to define four scaling categories,
\begin{align}\label{eq:categories}
   \{X,Y,Z,W\} = \{(x, R_X), (y,R_Y), (z, R_Z), (w, R_W)\}\,.
\end{align}

For CKM, the $X$ and $Z$ categories are parametrically suppressed while $Y$ and $W$ are order one; for PMNS, since $u$ and $v$ are of order one, all four have the same parametric scaling governed by $\kappa$.

Fixing a side ratio bounds its opposite angle from above, for example $\sin x\leq R_X$, whereas fixing a small angle bounds the corresponding side ratio from below and allows it to acquire substantial variations,  $R_X \ge \sin x$. Hence, in a sense, a fixed ratio imposes a maximum amount of $CP$-violation in that triangle, whereas fixing an angle effectively imposes a minimum amount of $CP$-violation. Further, as noted above, while $w$ is not independent of the other small angles, the four side ratios, due to their dependence on $\gamma$, Eq.~\eqref{eq:hierarchy-labelled-ratios}, are indeed generically independent. An angle and its associated side ratio therefore constrain the
mixing strengths in different ways. 

\subsubsection{A representative scan}

\begin{figure*}[tbh]
\centering
\noindent\makebox[\textwidth]{
\includegraphics[width=\textwidth
,   trim=10pt 5pt 10pt 0pt,    clip
    ]{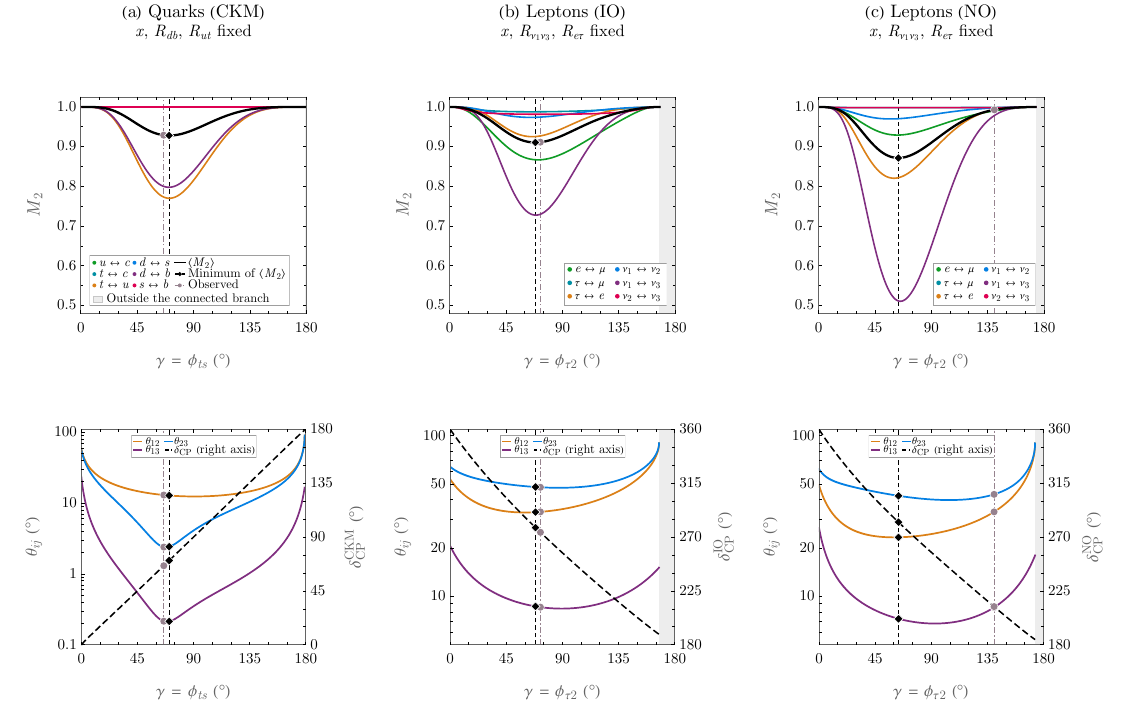}
}
\caption{ Magic and reconstructed mixing parameters along the common fixed-$(x,R_Y,R_W)$ slicing for CKM, PMNS IO, and PMNS NO. The upper panels show the six channel magics and their mean, $\langle M_2 \rangle$. The lower panels show the three mixing angles on the logarithmic left axis and $\delta_{\rm CP}$ on the linear right axis. Black diamonds and dashed vertical lines mark the $\langle M_2 \rangle$ minimum; gray circles and dotted-dashed vertical lines mark the observed values.  For the chosen fixed inputs, the nonzero angles of the relevant unitarity triangles restrict the physical range of $\gamma$. Gray shading marks the region outside this range. The $CP$ orientation is chosen to contain the experimentally observed phase.}
\label{fig:common-invariant-magic-parameters}
\end{figure*}

\begin{table*}[tb]
\centering
\renewcommand{\arraystretch}{1.1}
\setlength{\tabcolsep}{5pt}
\begin{tabular*}{\textwidth}{@{\extracolsep{\fill}}l ccc ccccc@{}}
\toprule
& \multicolumn{3}{c}{Fixed inputs} & \multicolumn{5}{c}{} \\
\cmidrule(lr){2-4}\cmidrule(lr){5-9}
Point & $x$ & $R_Y$ & $R_W$ & $\gamma\,(^\circ)$
& $\theta_{12}\,(^\circ)$ & $\theta_{23}\,(^\circ)$ & $\theta_{13}\,(^\circ)$ & $\delta_{\rm CP}\,(^\circ)$ \\
\midrule
CKM Best-fit     & 1.081 & 0.390 & 0.406 & 66.1 & 13.01 & 2.401 & 0.216 & 66.1 \\
CKM minimum      &       &       &       & 70.4 & 12.81 & 2.426 & 0.215 & 70.5 \\
\addlinespace
PMNS IO Best-fit & 11.41 & 0.430 & 0.289 & 72   & 33.68 & 47.9  & 8.59  & 274  \\
PMNS IO minimum  &       &       &       & 68   & 33.52 & 48.1  & 8.68  & 278  \\
\addlinespace
PMNS NO Best-fit & 6.1   & 0.540 & 0.375 & 140  & 33.68 & 43.3  & 8.56  & 212  \\
PMNS NO minimum  &       &       &       & 64   & 23.38 & 42.4  & 7.27  & 282  \\
\bottomrule
\end{tabular*}
\caption{Experimental best-fit values and average-magic minima for the common fixed-$(x,R_Y,R_W)$ slicing. The three invariant inputs are held at their respective values computed from the experimental values given in Table~\ref{tab:mixinginputs}, while the remaining columns give the corresponding mixing parameters. All angles, including $x$, are in degrees. The ratios $R_Y$ and $R_W$ are dimensionless.}
\label{tab:common-invariant-minima}
\end{table*}

We now investigate whether the phase favored by magic depends on which quantities we hold fixed. For each scan, we select three independent inputs from three distinct categories, Eq.~\eqref{eq:categories}, and fix them at the values inferred from the central mixing parameters in Table~\ref{tab:mixinginputs}. We then vary $\gamma$ to locate the minimum of magic; in the case of degenerate minima, we pick the one in the interval that includes the physical point.~\footnote{For example in Sec.~\ref{subsec:deltaCP}, we pick the $\delta_{\rm CP}$ minimum in the interval $(0,\pi)$ for CKM and in $(\pi,2\pi)$ for PMNS.} 

We first follow a particular scan in detail. 
For the representative scan shown in Fig.~\ref{fig:common-invariant-magic-parameters}, we choose a parametrization that explicitly illustrates the effect of allowing the mixing angles to vary while constraining the hierarchy relations. We use the same invariant input set, $(x,R_Y,R_W)$, for the CKM and both the PMNS orderings, fixing these quantities at their respective best-fit values. This choice corresponds to $(x,R_{db},R_{ut})$ for CKM and $(x,R_{\nu_1\nu_3},R_{e\tau})$ for PMNS. The lower panels show the accompanying variation of the three mixing angles and $\delta_{\rm CP}$, making the distinction from the PDG
phase scan explicit.

Table~\ref{tab:common-invariant-minima} lists the reconstructed parameters at the $\langle M_2 \rangle$ minima. Since the mixing angles also vary along with $\gamma$, the comparison with experiment includes their reconstructed values at the magic minimum. For the CKM and PMNS IO, these show very good numerical agreement with their measured central values, with shifts that are small but can be in some cases of a few standard deviations, due to the smallness of the errors in the current fits.  For CKM, the preferred geometry again contains a nearly right angle, $\alpha = 86.7^\circ$, with $\delta_{\rm CP} =  70.5^\circ$.  For PMNS IO, 
$\delta_{\rm CP} = 278^\circ$, which  lies near the observed central value $274^\circ$.
For PMNS NO, the minimum instead gives $\theta_{12}\simeq23.4^\circ$, $\theta_{13}\simeq7.3^\circ$, and $\delta_{\rm CP}\simeq282^\circ$, well displaced from the current central values. As emphasized before, all these PMNS features depend strongly on the current uncertainties on $\delta_{\rm CP}$ and will be probed by the DUNE and Hyper-Kamiokande experiments in the near future.

\subsubsection{Dependence on the choice of inputs}

We now repeat the scan for every allowed choice of inputs.  For the CKM matrix, the result depends on how the order-one categories are represented. There are large differences between representing the order-one categories by the small angles $y$ and $w$ or the ratios 
 $R_Y = R_{db}$ and $R_W = R_{ut}$, respectively. 
 The predicted value of $\alpha$ becomes close to the experimental values only when the ratios $R_Y$ or $R_W$ are taken as inputs whenever the $Y$ or $W$ categories are selected, respectively, while the suppressed categories $X$ and $Z$ can be represented by either their angles or their side ratios.

This sensitivity can be understood from the geometry of the $db$ triangle. Fixing the small angle $y = \beta$, instead of the side ratio $R_Y = R_{db}$ opposite to it, leaves the ratio of the two sides adjacent to $\beta$ free. According to Eq.~(\ref{eq:area-fixed-angle}), the normalized area is then maximized when these two sides are equal, driving the triangle towards an isosceles shape with $\alpha \simeq \gamma \simeq (\pi - \beta)/2 \simeq 78^\circ$, far from the observed values. Hence, the nearly right angle $\alpha_* \simeq 87^\circ$ is obtained only when the order-one categories are represented by the side ratios $R_Y = R_{db}$ and $R_W = R_{ut}$.

We therefore list only the scans in which the order-one categories $Y$ and
$W$ are represented by their side ratios.
This gives a total of 12 scans. The reconstructed mixing parameters, angles and side
ratios at the magic minima corresponding to these scans are shown in Tables~\ref{table:scanCKM} and \ref{table:scanCKMpdg} in Appendix~\ref{app:extrafigures}. 
Among these 12 scans, the one corresponding to choosing  $(R_X,R_Y,R_Z)$ keeps the reconstructed mixing angles nearly constant and closely approximates the fixed-angle
$\delta_{\rm CP}$ scan given in Sec.~\ref{subsec:deltaCP}. 

The values of $\alpha$ and $\delta_{\rm CP}$ selected by magic
minimization are very stable under the choice of hierarchy inputs.
Over the 12 scans, $\alpha$ varies only between $86.3^\circ$ and
$87.0^\circ$, and $\delta_{\rm CP}\simeq\gamma$ between $70.1^\circ$ and
$70.9^\circ$, while $\beta$ remains within $0.06^\circ$ of its best-fit
value. The preferred geometry is therefore always nearly right-angled
$db$ and $ut$ triangles, independently of whether the suppressed categories are
specified by angles or by side ratios. Compared with the direct
determinations, $\alpha$ lies $0.6$--$0.8\sigma$ and $\delta_{\rm CP}$
$1.4$--$1.7\sigma$ above the measured values, whereas with respect to
the global fit the differences are $2.5$--$2.9\sigma$ in $\alpha$ and
$2.9$--$3.4\sigma$ in $\delta_{\rm CP}$.

In comparison, the PMNS case is less restrictive. Each selected category may be represented by either its small angle or an associated side ratio. In addition to the full  ${X,Y,Z,W}$ set,
there is an additional triangle side ratio that scales like $R_W$: $Q_W \equiv Q_{e\tau} = |U_{e3}U_{\tau 3}|/|U_{e 1}U_{\tau 1}|=
\sin w/\sin(\gamma-x+z)$. This is added to the $W$-category. 
In total,
this gives 44 scans. From the definition $w= x+y-z$, four of these scans are over the same space.
Hence, we keep  $(x,y,z)$ and discard the other three degenerate scans, making 41 independent scans.
These are shown in Tables~\ref{table:scanPMNSIO} and \ref{table:scanPMNSNO} in Appendix \ref{app:extrafigures}. The results are close to experimental
observation only for the IO inputs, as in the $\delta_{\rm CP}$ scan. In all 41 IO scans, the mixing angles stay
within 1.2$\sigma$ of the observed ones. For the NO inputs, instead, the values selected by magic minimization are well displaced from the current best-fit values. The disagreement between the experimental values and those predicted by magic minimization has a similar origin as the one for $\delta_{\rm CP}$ discussed in previous sections.

\section{Discussion and Conclusions}
\label{sec:discussion}

In this work, we have investigated whether quantum nonstabilizerness can provide a useful characterization of the flavor structure of the SM. We construct rephasing-invariant path states from the coherent sum over intermediate mass-eigenstates appearing in physical charged-current scattering amplitudes, with coefficients fixed by products of mixing matrix elements that arise directly from the interaction.  Their magic is invariant under arbitrary fermion-field rephasings. 
These states therefore provide
a possible connection between the magic of physical SM amplitudes and the observed pattern of fermion mixing.

A central result of our analysis is that the magic of these path states has a direct geometric interpretation. For off-diagonal transitions, unitarity requires the three complex path coefficients to form a unitarity triangle, and the stabilizer R\'enyi-2 entropy is determined entirely by its normalized area. Consequently, as any of the physical mixing parameters are varied, minima of the path-state magic correspond to maxima of the normalized unitarity-triangle area. The stabilizer limit corresponds to an equilateral normalized unitarity triangle, while a collapsed triangle has maximal magic within this family of states. Thus, the quantum-resource content of the coherent flavor paths is encoded directly in the shape of the unitarity triangles. As different flavor-changing channels correspond to different magic, we use the magic averaged over the six channels 

to investigate its dependence on mixing parameters.

For the $CP$-violating phase $\delta_{\rm CP}$, the geometric correspondence above produces particularly interesting results. In the CKM sector, the interplay between the common triangle area and the channel-dependent normalization shifts the magic minima away from maximal $CP$ violation and 

leads to $\delta_{\rm CP}$ values close to the experimentally measured ones.
Geometrically, the dominant $ut/db$ triangles are driven toward nearly right-angled configurations.
The corresponding $\alpha \simeq 87^\circ$ 
is 0.8$\sigma$ above its direct determination
and 2.5$\sigma$ below the global-fit value, while the phase itself is 3.4$\sigma$ above the global-fit value and 1.7$\sigma$ 
above the direct one; both
will be tested by future  LHCb and Belle II measurements~\cite{LHCb:2018roe,Vagnoni:2025qfv,Belle-II:2018jsg,Belle-II:2022cgf}. In the PMNS sector, the phase dependence of the normalization is weaker, so that the magic minima remain close to maximal $CP$ violation for either mass ordering.   The current experimentally preferred phase for IO lies close to these minima, while that for NO, the ordering favored by recent global fits, does not; for NO, $|\sin \delta_{\rm CP}| \simeq 1$ is disfavored at about 2$\sigma$. Our prediction for maximal $CP$ violation will be probed by future experimental determinations of the $CP$-violating phase at the Hyper-Kamiokande and DUNE experiments~~\cite{Hyper-Kamiokande:2025fci,DUNE:2024wvj}.

Since magic minimization alone cannot determine the observed mixing hierarchies, we propose invariant parameterizations that incorporate this information as input, allowing us to test whether the agreement persists beyond the fixed-angle PDG trajectory. We supply three independent hierarchy inputs through triangle angles and side ratios, and vary the remaining invariant phase. The mixing angles and $\delta_{\rm CP}$ then change together, allowing the collective magic minimum to test their correlated values. 

For CKM, the agreement holds only when the order-one categories $Y$ and $W$ are specified by side ratios. 
For PMNS IO, on the other hand, all the scans 
result in experimentally consistent mixing angles
and $\delta_{\rm CP}$, 
retaining the close agreement found for IO in the $\delta_{\rm CP}$ scans. The PMNS NO minima instead exhibit substantially larger departures from the observed mixing angles and the global best-fit $\delta_{\rm{CP}}$. 
Since magic minimization prefers close to maximum $CP$ violation for both mass orderings, this apparent discrepancy 

 reflects the different best-fit inputs of IO vs. NO, not a sensitivity of magic to mass ordering. Altogether, these comparisons test what magic
minimization can determine once the hierarchy information is supplied.

Our results suggest a possible connection between the magic  
of physical SM amplitudes and the observed pattern of fermion mixing. The path-state construction is fixed by the flavor structure of the charged-current interaction, while its magic is directly related to the geometry of the corresponding unitarity triangles, and therefore to the balance of the $CP$-odd and $CP$-even dependence of the unitarity triangles. Whether these correlations reflect a deeper principle governing flavor mixing remains an open question. Extending this construction to other interactions and processes may help determine whether analogous connections between quantum resources and physical parameters arise elsewhere in the SM and beyond.

\section*{Acknowledgements}
We thank N. McGinnis for early collaboration. We also thank A. Martin and A. Delgado for insightful discussions. The work of CA and SI was supported in part by funding from the Canada First Research Excellence Fund through the Arthur B. McDonald Canadian Astroparticle Physics Research Institute, and by the Natural Sciences and Engineering Research Council of Canada (NSERC) under grant number SAPIN-2022-00024. NRS is supported by, and CP is partially supported by the U.S. Department of Energy under Contract No. DE-SC0007983. The work of CW\ at the University of Chicago has been supported by the DOE grant DE-SC0013642, and by a Distinguished Visiting Research Chair at the Perimeter Institute for Theoretical Physics.
This work was supported in part by a grant of access to OpenAI models through the ChatGPT for Academic Researchers program. The research of MC at Perimeter Institute is supported in part by the Government of Canada through the Department of Innovation, Science
and Economic Development and by the Province of Ontario through the Ministry of Colleges and Universities.

\section*{Appendices}
\appendix
\appendix

\section{Relation of the path states to physical amplitudes}
\label{app:path-amp}

The flavor-dependent part of the transition amplitude has the form
\begin{align}
\mathcal{M}_{i\to f}
={}
\sum_{j=1}^{3}
U_{fj}^{*}U_{ij}\,
&\langle f|\bar q_f^{\,s}(x)|0\rangle\,
\langle 0|q_i^{\,\sigma}(y)|i\rangle \,
\Gamma^\mu_{\beta s}\,
\Gamma^\nu_{\alpha\sigma}\, \notag\\
& \times
\langle 0|T\!\left\{
q_j^{\,\beta}(x)\bar q_j^{\,\alpha}(y)
\right\}|0\rangle \, ,\label{eq:transition-amplitude}
\end{align} 
where the Lorentz indices $\mu$ and $\nu$ are contracted with the remaining external lines of the process and $\{s,~\sigma, ~\alpha,~\beta\}$ are the usual spinor indices. The time-ordered contraction on the second line of Eq.~\eqref{eq:transition-amplitude} is the usual propagator for the intermediate mass eigenstate $j$,
\begin{equation}
\langle 0|T\!\left\{
q_j^\beta(x)\bar q_j^\alpha(y)
\right\}|0\rangle
=
S_j^{\beta\alpha}(x-y)\, .
\label{eq:propagator}
\end{equation}
However, rather than immediately performing this contraction, we leave the intermediate field pair open to expose the coherent superposition over the three intermediate mass-eigenstate paths. Denoting the corresponding single-particle Fock states by 
$\bar{q}^\alpha_j(x)\ket{0}$ and 
$q^\alpha_j(x)\ket{0}$, with the usual QFT normalization understood, we define the coherent path state as 
\begin{align}
\ket{\psi(x,y)}_{i\leftrightarrow f}
&= \frac{1}{\sqrt{\mathcal{N}_{if}}} \sum_{j=1}^{3} U_{fj}^{*}U_{ij}\left[\Theta(x_0-y_0)\bar{q}_j(y)\ket{0} \right.\nonumber \\
&\qquad \qquad \qquad \qquad~\, \left. +\Theta(y_0-x_0)q_j(x)\ket{0}\right]\, ,
\label{eq:path-state}
\end{align}
 where the subscripts $0$ denote the temporal components and
\begin{equation}
\mathcal{N}_{if}=\sum_{j=1}^{3}|U_{fj}|^2|U_{ij}|^2 \, .\label{eq:path-normalization}
\end{equation}
In Eq.~\eqref{eq:path-state} and below, we have suppressed the spinor indices for convenience.



To recover the propagation associated with the intermediate paths, we define the closing state 
\begin{align}
\bra{\mathcal C(x,y)}
& \equiv \nonumber \\
& \sum_{j=1}^{3}\left[\Theta(x_0-y_0)\bra{0}q_j(x)  -\Theta(y_0-x_0)\bra{0}{\bar{q}}_j(y)\right]\, .
\label{eq:closing-state}
\end{align}
Its time-ordered pairing with the path state gives
\begin{equation}
\langle\mathcal C(x,y)\ket{\psi(x,y)}_{i\leftrightarrow f}= \frac{1}{\sqrt{\mathcal N_{if}}} \sum_{j=1}^{3} U_{fj}^{*}U_{ij}\, S_j(x-y)\, , \label{eq:path-closing}
\end{equation}
and therefore reconstructs the coherent intermediate-state sum appearing in the physical transition amplitude, up to the normalization and the external spinor and vertex factors. Thus, the path state does not replace the propagating intermediate fermions; it isolates the flavor information carried by their coherent relative weights in the physical amplitude.

The closing functional $\bra{\mathcal C(x,y)}$ contains all possible intermediate paths with equal weight. Thus, our construction separates two structures that are combined in the conventional Feynman amplitude: the interaction assigns the coherent relative weights $U_{fj}^{*}U_{ij}$ to the intermediate paths, while the closing contraction restores their propagation and coherently recombines them. We emphasize again, that these states  $\ket{\psi(x,y)}_{i\leftrightarrow f}$ are rephasing invariant under unphysical fermion phases. 

\section{Geometric Form of the Path-State Magic}
\label{app:M2-geometry}
Here we derive the relation between the stabilizer R\'enyi-2 entropy of the path state, Eq.~(\ref{eq:app-zj}), and the geometry of the corresponding unitarity triangle. 
For a single qutrit, the stabilizer R\'enyi-2 entropy is
\begin{equation}
M_2(\ket{\psi}) =-\log_2\!\left[\frac{1}{3}\sum_{m,n=0}^{2}
\left|\bra{\psi}X^mZ^n\ket{\psi}\right|^4\right]\,.
\label{eq:app-M2}
\end{equation}
The eight nonidentity WH operators occur in conjugate pairs. Thus only four independent expectation values are required. With $\omega=e^{2\pi i/3}$, these may be chosen as
\begin{align}
p_{01}&= r_1^2+\omega r_2^2+\omega^2r_3^2\,, \label{eq:app-r01}\\
p_{10} &= r_1r_3e^{i\phi_3} +r_1r_2e^{-i\phi_2}+r_2r_3e^{i(\phi_2-\phi_3)}\,, \label{eq:app-r10}\\
p_{11}&=\omega^2r_1r_3e^{i\phi_3}+r_1r_2e^{-i\phi_2}+\omega r_2r_3e^{i(\phi_2-\phi_3)}\,,\label{eq:app-r11}\\
p_{12}&=\omega r_1r_3e^{i\phi_3}+r_1r_2e^{-i\phi_2}+\omega^2r_2r_3e^{i(\phi_2-\phi_3)}\,.\label{eq:app-r12}
\end{align}
The remaining expectation values have the same absolute values as these conjugate partners, while $p_{00}=1$. Hence
\begin{equation}
M_2=-\log_2\!\left[\frac{1+2|p_{01}|^4+2|p_{10}|^4+2|p_{11}|^4+2|p_{12}|^4}{3}\right]\,.
\label{eq:app-M2-four}
\end{equation}

To reduce this expression, define
\begin{equation}
s=r_1^2r_2^2+r_1^2r_3^2+r_2^2r_3^2, \qquad t=r_1^2r_2^2r_3^2\,, \label{eq:app-st}
\end{equation}
and
\begin{equation}
Q
=
\left|
r_1+r_2e^{3i\phi_2}+r_3e^{3i\phi_3}
\right|^2\,.
\label{eq:app-Q}
\end{equation}
For the diagonal WH pair,
\begin{align}
|p_{01}|^2
&=
r_1^4+r_2^4+r_3^4
-r_1^2r_2^2-r_1^2r_3^2-r_2^2r_3^2
\nonumber\\
&=
1-3s\,,
\label{eq:app-r01sq}
\end{align}
where $r_1^2+r_2^2+r_3^2=1$ was used in the second line.

For the three independent shift-type expectation values, their squared magnitudes obey
\begin{equation}
|p_{10}|^2+|p_{11}|^2+|p_{12}|^2
=
3s\,,
\label{eq:app-shift-second}
\end{equation}
while their fourth powers satisfy
\begin{equation}
|p_{10}|^4+|p_{11}|^4+|p_{12}|^4
=
3s^2+6tQ\,.
\label{eq:app-shift-fourth}
\end{equation}
The stabilizer R\'enyi-2 entropy is therefore
\begin{align}
\frac{1}{3}\sum_{m,n=0}^{2}|p_{mn}|^4
&=
\frac{1}{3}
\left[
1+2(1-3s)^2+2(3s^2+6tQ)
\right]
\nonumber\\
&=
1-4s+8s^2+4tQ \nonumber\\
 &= 2^{- M_2(\ket{\psi})}\,.
\label{eq:app-M2-stq}
\end{align}

For the path states, the magnitudes $r_j$ are the side lengths of the corresponding unitarity triangle. The area of a triangle is related to the magnitude of its sides by, 
\begin{align}
16 A_\psi^2
=
(r_1+r_2+r_3)
(-r_1+r_2+r_3) \nonumber\\ 
\qquad \qquad\times 
(r_1-r_2+r_3)
(r_1+r_2-r_3)\,.
\label{eq:app-Heron}
\end{align}
Using the state normalization, Eq.~\eqref{eq:app-path-state}, we see that
\begin{equation}
r_1^4+r_2^4+r_3^4=1-2s,
\end{equation}
which together with the definition of $s$, gives
\begin{equation}\label{eq:Ains}
16A_\psi^2=4s-1\,,
\end{equation}
and hence
\begin{equation}
s=\frac{1}{4}+4A_\psi^2\,.
\label{eq:app-s-area}
\end{equation}

The remaining combination $tQ$, which contains explicit phases, can be simplified directly using the triangle closure condition. Since $z_j=r_je^{i\phi_j}$,
$r_je^{3i\phi_j}=z_j^2/z_j^*$\,, 
its definition may be written as
\begin{align}
tQ
&=
\left|
z_1^2z_2^*z_3^*
+z_2^2z_1^*z_3^*
+z_3^2z_1^*z_2^*
\right|^2\,.
\end{align}
Using $z_3=-(z_1+z_2)$ and its complex conjugate, the quantity inside the absolute value reduces to
\begin{equation}
-\left(z_1z_2^*-z_1^*z_2\right)^2\,.
\end{equation}
The area of the triangle is
\begin{equation}
A_\psi =\frac12 \left|\operatorname{Im}(z_1z_2^*)\right| = \frac14 \left|z_1z_2^*-z_1^*z_2\right|\,.
\end{equation}
It therefore follows immediately that
\begin{equation}
tQ=256A_\psi^4\,.
\label{eq:app-tQ-area}
\end{equation}

Substituting Eqs. \eqref{eq:Ains}, \eqref{eq:app-s-area} and \eqref{eq:app-tQ-area} into Eq. \eqref{eq:app-M2-stq}, we obtain
\begin{align}
M_2(\ket{\psi})
&=-\log_2\!\left[
-16 A_\psi^2
+\frac{1}{2}\left(1+16A_\psi^2\right)^2 
+4\left(256 A_\psi^4\right)
\right]
\nonumber\\
&=
-\log_2\!\left[
\frac12+1152A_\psi^4
\right]\,.
\label{eq:app-M2-area}
\end{align}

\section{Normalized Area and $CP$ Violation}
\label{app:AifCP}
The normalized area has a direct physical meaning. Absorbing the
propagator $S_j$ of Eq.~(\ref{eq:propagator}) and the external factors of Eq.~(\ref{eq:transition-amplitude})
into $G_j$, we write the $i\to f$ amplitude and that of the
$CP$-conjugate process as
\begin{equation}\label{eq:C1}
\mathcal{M}=\sum_{j=1}^{3} \lambda_j G_j \, ,
\qquad
\overline{\mathcal{M}}=\sum_{j=1}^{3} \lambda_j^* G_j \, ,
\qquad
\lambda_j \equiv U^*_{jf}U_{ji} \, ,
\end{equation}
where $G_j$ is the mass- and kinematics-dependent factor of the intermediate path $j$, which is unchanged under $CP$ up to external factors common to both amplitudes. Since $\sum_j\lambda_j=0$, both amplitudes depend only on differences of $G_j$ and vanish for degenerate intermediate masses, as required by the GIM mechanism. Unitarity further implies
\begin{eqnarray}
|\mathcal{M}|^2 & \le & \mathcal{N}_{if}\,\mathcal{N}_G \, \qquad\qquad \mathrm{and}, \label{eq:C2}\\
\bigl|\,|\mathcal{M}|^2-|\overline{\mathcal{M}}|^2\bigr|
 & = & 4\,|J|\;\bigl|\mathrm{Im}\!\left(G_1G_2^*+G_2G_3^*+G_3G_1^*\right)\bigr|\, ,
\nonumber\\
&& \label{eq:ratediff}
\end{eqnarray}
where $\mathcal{N}_G\equiv\tfrac13\sum_{j<k}|G_j-G_k|^2$ measures the GIM-surviving part of the dynamics. The combination $\mathrm{Im}(G_1G_2^*+G_2G_3^*+G_3G_1^*)$ is twice the signed area of the triangle with vertices $G_j$ in the complex plane, whose squared sides sum to $3\mathcal{N}_G$. Among triangles with this sum of squared side lengths, the equilateral
triangle has the largest area, $\sqrt{3}\,\mathcal{N}_G/4$.
At fixed $\mathcal{N}_G$ the $CP$-odd rate difference, Eq.~\eqref{eq:ratediff}, is therefore at most $2\sqrt{3}\,|J|\,\mathcal{N}_G$, so that
\begin{equation}
\frac{\max_G\,\bigl|\,|\mathcal{M}|^2-|\overline{\mathcal{M}}|^2\bigr|}       {\max_G\,|\mathcal{M}|^2}\, =\frac{2\sqrt{3}\,|J|}{\mathcal{N}_{if}}=\mathcal{A}_{if}\,.
\end{equation}
The normalized area is therefore the maximal $CP$-violation possible in
the transition relative to its maximal rate, a property of the mixing matrix alone, and $M_2$ is a monotonically decreasing function of it.

Neutrino oscillations provide a case in which the coherent sum is realized by on-shell propagation. The vacuum oscillation amplitude,
\begin{equation}
A(\nu_\alpha \to \nu_\beta) = \sum_{j=1}^{3} U^*_{\alpha j} U_{\beta j}\,
e^{-i m_j^2 L/2E}\,,
\end{equation}
has the form of Eq.~(\ref{eq:C1}) with the coefficients of the charged-lepton path state $|\psi\rangle_{\alpha\leftrightarrow\beta}$ and $G_j = e^{-i m_j^2 L/2E}$. The path state is then the neutrino state
produced in association with $\ell_\alpha$, with each mass component weighted by its amplitude to be detected in association with $\ell_\beta$. At $L=0$ the amplitude vanishes because $\sum_j z_j = 0$. For $L\neq 0$ in these $G_j$, 
Eqs.~(\ref{eq:C2}) and~\eqref{eq:ratediff} reproduce the standard expression $|P_{\alpha\beta} - \bar P_{\alpha\beta}| = 16\,|J|\,
|\sin\Delta_{21}\sin\Delta_{32}\sin\Delta_{31}|$, with
$\Delta_{jk} = \Delta m^2_{jk} L/4E$, whose maximum over the relative oscillation phases is
$6\sqrt{3}\,|J|$, while $P_{\alpha\beta} \le 3\,\mathcal{N}_{\alpha\beta}$.
Hence
\begin{equation}
\frac{\max |P_{\alpha\beta} - \bar P_{\alpha\beta}|}
{3\mathcal{N}_{\alpha\beta}}
=\frac{2\sqrt{3}|J|}{\mathcal{N}_{\alpha\beta}}
=\mathcal{A}_{\alpha\beta}\,,
\end{equation}
so that the normalized area is the maximal $CP$-violating probability difference relative to the bound on the appearance probability.
Minimizing the magic of these channels maximizes this ratio.

\section{Mixing Angle and Invariant Scans}

\label{app:extrafigures}

\begin{figure*}[t]
    \centering
    \begin{minipage}[t]{0.48\textwidth}
        \centering
        \text{(a)} 
        \par
        \vspace{2mm}
    \includegraphics[width=0.89 \linewidth]{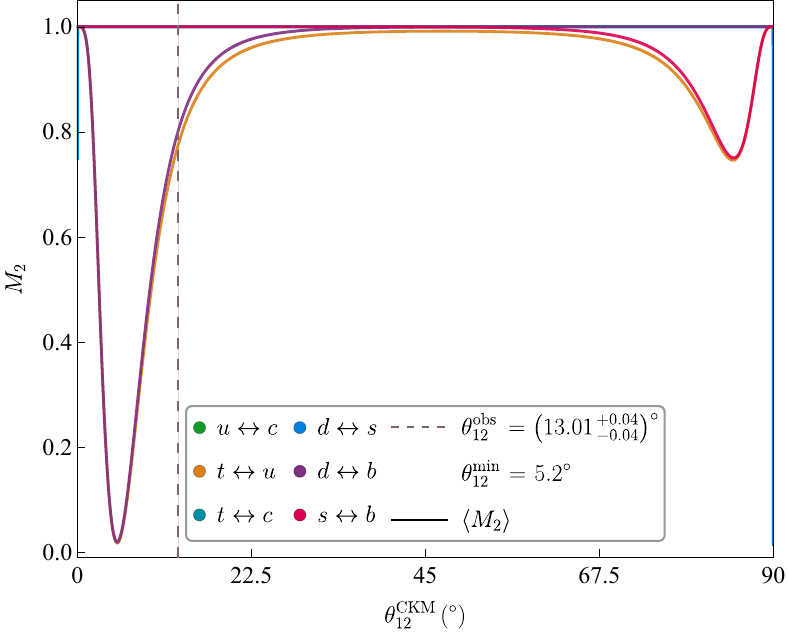}
    \end{minipage}
    \hfill
    \begin{minipage}[t]{0.48\textwidth}
        \centering
        \text{(b)} 
        \par
        \vspace{2mm}
    \includegraphics[width=0.89 \linewidth]{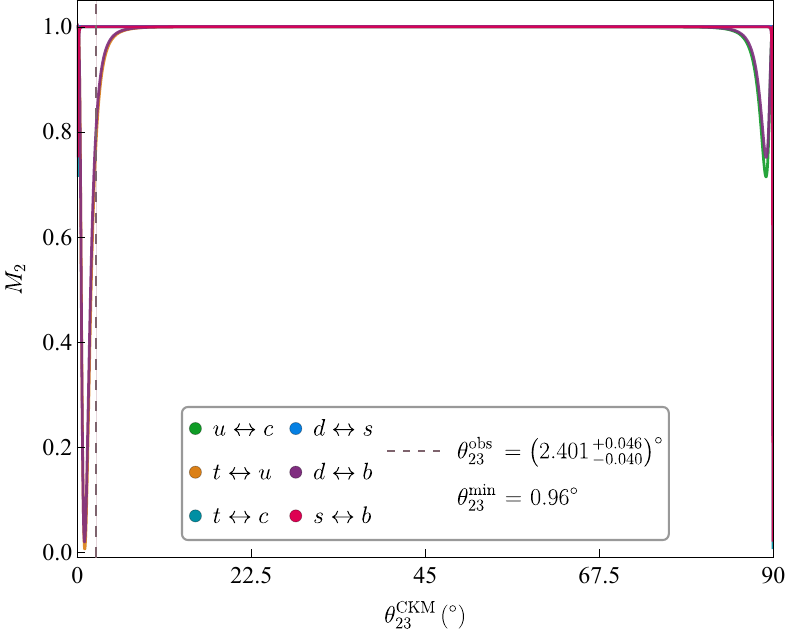}
    \end{minipage}
    \caption{
     $M_2$ as a function of the CKM mixing angles (a) $\theta_{12}$ and (b) $\theta_{23}$, with all other mixing parameters fixed to their experimentally measured central values. The six curves correspond to the off-diagonal quark transition path states $|\psi\rangle_{i\leftrightarrow f}$. The purple dashed lines indicate the experimentally measured values. The experimental values of the mixing angles as well as the value of the mixing angle at the magic minimum are also listed in each panel.} \label{fig:CKM1223}
\end{figure*}
\begin{figure*}[tb]
    \centering
    \begin{minipage}[t]{0.48\textwidth}
        \centering
        \text{(a)}
        \par
        \vspace{2mm}
        \includegraphics[width=\linewidth]{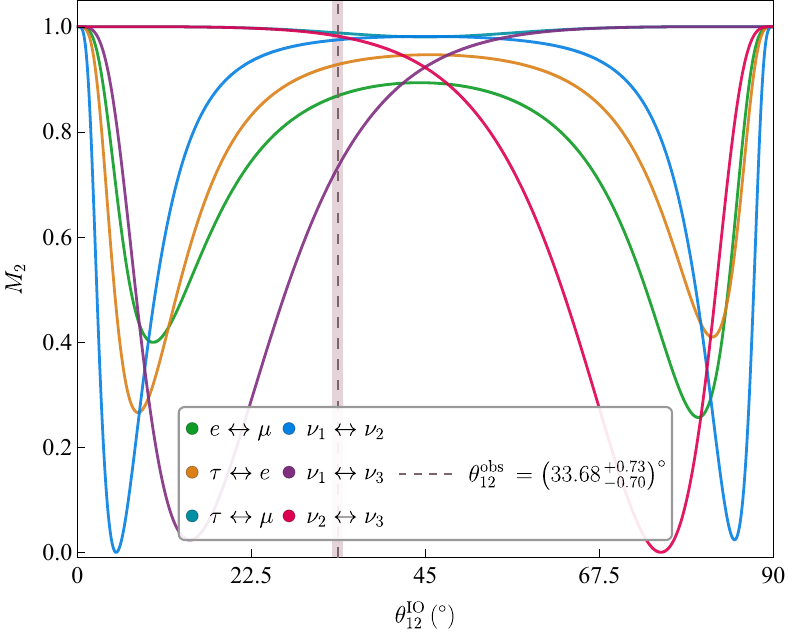}
    \end{minipage}
    \hfill
    \begin{minipage}[t]{0.48\textwidth}
        \centering
        \text{(b)} 
        \par
        \vspace{2mm}
        \includegraphics[width= \linewidth]{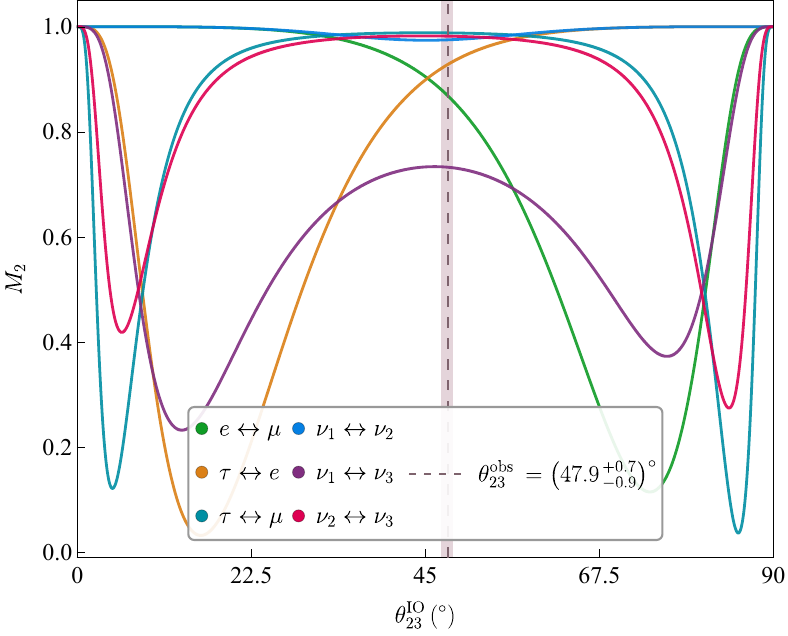}
    \end{minipage}
    \caption{
    Same as Fig.~\ref{fig:CKM1223}, but for the lepton sector, PMNS IO. PMNS NO results are similar.
    }
    \label{fig:PMNS1223}
\end{figure*}
\begin{figure*}[tb]
    \centering
    \begin{minipage}[t]{0.48\textwidth}
        \centering
        \text{(a)} 
        \par
        \vspace{2mm}
        \includegraphics[width= \linewidth]{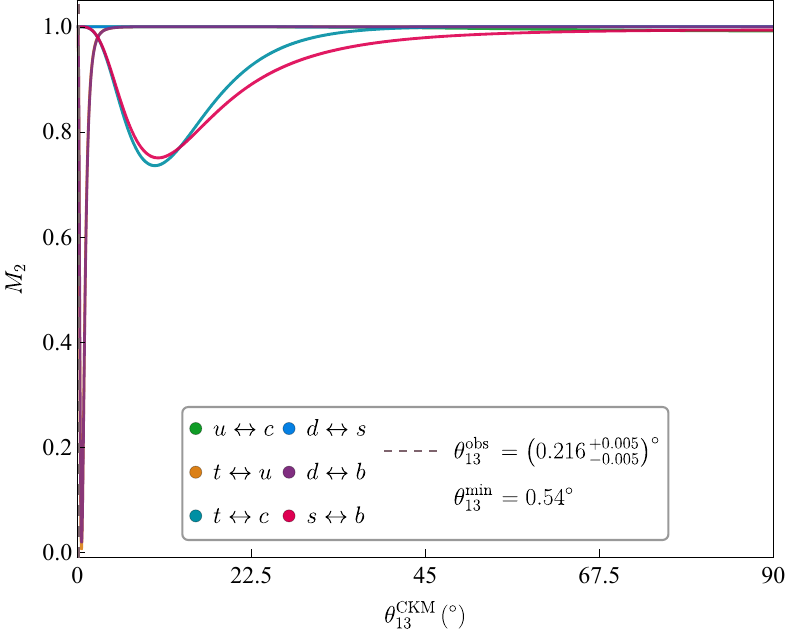}
    \end{minipage}
    \hfill
    \begin{minipage}[t]{0.48\textwidth}
        \centering
        \text{(b)}
        \par
        \vspace{2mm}
        \includegraphics[width= \linewidth]{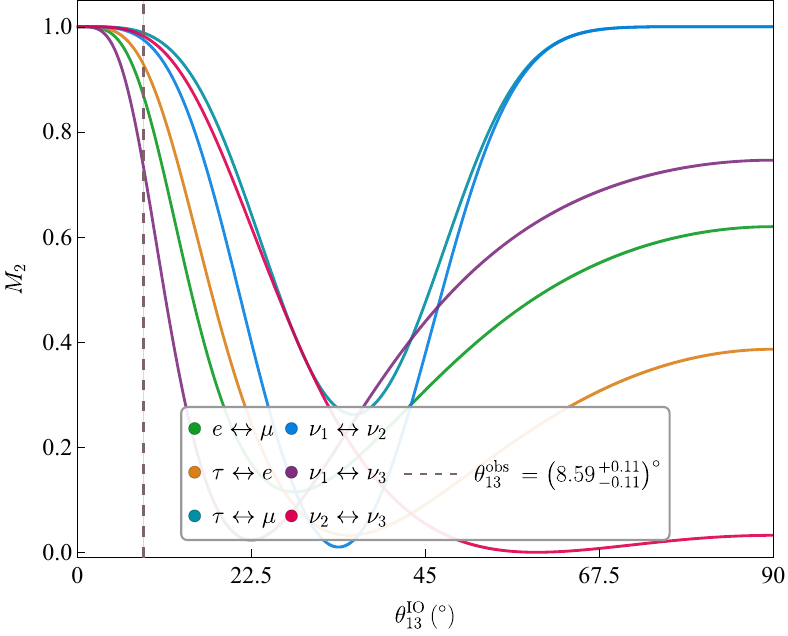}
    \end{minipage}
    \caption{
    Same as Figs.~\ref{fig:CKM1223} and \ref{fig:PMNS1223}, but as a function of  $\theta_{13}$ for both the (a) CKM and (b) PMNS IO matrices. }
    \label{fig:CKMPMNS13}
\end{figure*}

\begin{table*}[!hbt]
\centering
\renewcommand{\arraystretch}{1.10}
\setlength{\tabcolsep}{4.5pt}
\caption{Invariant hierarchy inputs for CKM and for PMNS with IO and NO. The best-fit columns use the central CKM and PMNS parameters in Table~\ref{tab:mixinginputs} from the PDG~\cite{ParticleDataGroup:2026mpi} and NuFIT~\cite{Esteban:2024eli}, respectively. (For the scans we only use these best-fit values.) For CKM, neutral-$B$ decay asymmetries determine $x=\beta_s$ and $y=\beta$ in the SM. The $db$ triangle side $R_Y=R_{db}=|V_{ud}V_{ub}|/|V_{cd}V_{cb}|$ is denoted $R_u$ in the CKMfitter Summer~2023 global fit and $R_b$ in the exclusive and inclusive semileptonic determinations. Both semileptonic determinations use $|V_{us}|$ from $K_{\ell3}$ decays. We reconstruct the CKM ratios from PDG magnitudes, using the average $|V_{ub}/V_{cb}|=0.093\pm0.003$ for $R_Y$ and $|V_{tb}|\simeq1$ for neutral-$B$ mixing inputs. We obtain $z$ from $R_Z$ and the measured $\gamma$, and $w=x+y-z$. The propagated uncertainties neglect input correlations. Also shown is the alternative ratio $Q_W=|U_{13}U_{33}|/|U_{11}U_{31}|$ used in the PMNS scans.}
\label{tab:hierarchy-category-inputs}
\begin{tabular}{@{}llclccc@{}}
\toprule
& & \multicolumn{3}{c}{CKM} & \multicolumn{2}{c}{PMNS Best Fit} \\
\cmidrule(lr){3-5}\cmidrule(l){6-7}
Category & Input & \shortstack{Best Fit} 
& \multicolumn{1}{c}{Published Determinations}
& \shortstack{Reconstructed from\\Direct Measurements} & IO & NO \\
\midrule
$X$ & $x=\phi_{11}$ & $1.081^\circ$ & $(1.52\pm0.37)^\circ$ ($B_s$ decays)
    & --- & $11.41^\circ$ & $6.1^\circ$ \\
    & $R_X$ & $0.02063$ & \multicolumn{1}{c}{---}
    & $0.02103\pm0.00098$ & $0.1981$ & $0.2178$ \\
\addlinespace
$Y$ & $y=\phi_{12}$ & $22.93^\circ$ & $(22.6^{+0.5}_{-0.4})^\circ$ ($B_d$ decays)
    & --- & $25.3^\circ$ & $13.7^\circ$ \\
    & $R_Y$ & $0.390$ & $0.3880^{+0.0052}_{-0.0042}$ (CKMfitter)~\cite{CKMfitter:Summer2023}
    & $0.403\pm0.014$ & $0.430$ & $0.540$ \\
    & & & $0.392\pm0.014$ (exclusive)~\cite{DeBruyn:2022zhw} & & & \\
    & & & $0.434\pm0.018$ (inclusive)~\cite{DeBruyn:2022zhw} & & & \\
\addlinespace
$Z$ & $z=\phi_{33}$ & $0.0377^\circ$ & \multicolumn{1}{c}{---}
    & $(0.0380\pm0.0022)^\circ$ & $20.0^\circ$ & $10.4^\circ$ \\
    & $R_Z$ & $0.000720$ & \multicolumn{1}{c}{---}
    & $0.000724\pm0.000038$ & $0.342$ & $0.367$ \\
\addlinespace
$W$ & $w=\phi_{23}$ & $23.98^\circ$ & \multicolumn{1}{c}{---}
    & $(24.08^{+0.62}_{-0.55})^\circ$ & $16.68^\circ$ & $9.5^\circ$ \\
    & $R_W$ & $0.406$ & \multicolumn{1}{c}{---}
    & $0.418\pm0.019$ & $0.289$ & $0.375$ \\
    & $Q_W$ & $0.448$ & \multicolumn{1}{c}{---}
    & $0.465\pm0.022$ & $0.291$ & $0.283$ \\
\bottomrule
\end{tabular}
\end{table*}

We first give the individual-channel PDG mixing-angle scans for CKM and PMNS described in Sec.~\ref{sec:mixingangles}. In Figs. \ref{fig:CKM1223},~\ref{fig:PMNS1223}, and \ref{fig:CKMPMNS13}, we scan over CKM and PMNS mixing angles, as per the PDG convention, while keeping all other parameters fixed to their experimental values. The experimental best-fit value is shown by the purple dashed line. The global minimum for each CKM mixing angle is also listed in each figure and shows the behavior discussed in the main text.

We then connect the scaling relations $(u,v, \kappa)$ with the standard PDG parameterization for the mixing matrices. Retaining the $CP$ orientation $\sigma= sgn~J $, 
\begin{equation}
\delta_{\rm CP} \equiv
  \sigma\!\left[
    \gamma + \arcsin\!\bigl(\kappa v(1-u)\sin\gamma\bigr)
  \right]
  \pmod{2\pi}\, .
\end{equation}
\vspace{0.01cm}

\noindent An exact representation of the mixing matrix in the PDG phase convention is then
\par\vspace{12pt}
\begin{widetext}
\begingroup\small
\begin{equation}
U_\sigma(u,v,\kappa,\gamma)=
\begin{pmatrix}
\sqrt{(1-u)\bigl[1-\kappa^2u(1-u)v(1-v)\bigr]}
& \sqrt{u\bigl[1-\kappa^2u(1-u)v(1-v)\bigr]}
& \kappa\sqrt{u(1-u)v(1-v)}\,e^{-i\delta_{\rm CP}} \\[2pt]
-\sqrt{u(1-v)}\bigl[1+\kappa(1-u)v\,e^{i\delta_{\rm CP}}\bigr]
& \sqrt{(1-u)(1-v)}\bigl[1-\kappa uv\,e^{i\delta_{\rm CP}}\bigr]
& \sqrt{v\bigl[1-\kappa^2u(1-u)v(1-v)\bigr]} \\[2pt]
\sqrt{uv}\bigl[1-\kappa(1-u)(1-v)\,e^{i\delta_{\rm CP}}\bigr]
& -\sqrt{(1-u)v}\bigl[1+\kappa u(1-v)\,e^{i\delta_{\rm CP}}\bigr]
& \sqrt{(1-v)\bigl[1-\kappa^2u(1-u)v(1-v)\bigr]}
\end{pmatrix}\, .
\label{eq:hierarchy-strength-moduli-matrix}
\end{equation}
\endgroup
\end{widetext}
This gives the full CKM matrix, including its complex phases, up to unobservable row and column rephasings. The same expression gives the Dirac part of PMNS; possible Majorana phases do not affect the triangle shapes or magic studied here. Changing $\sigma$ conjugates $U_\sigma$ and leaves all magnitudes and internal angles unchanged.

As described in Sec.~\ref{sec:physphase}, for each scan, we vary $\gamma$ while holding fixed one input from each of three distinct categories $\{(R_W,w),(R_X,x),(R_Y,y),(R_Z,z)\}$. We fix these inputs at the values inferred from the global best-fit mixing parameters in Table~\ref{tab:mixinginputs}. Table~\ref{tab:hierarchy-category-inputs} lists these values, including also the directly measured/reconstructed quantities. Also shown is the alternative side ratio $Q_W$ used
in the PMNS scans.

Recall that in the CKM case, we can select only $R_Y$ from category $Y$ and $R_W$ from category $W$. This gives a total of 12 scans. The reconstructed mixing parameters, angles and side ratios at the magic minima corresponding to these scans are listed in Tables~\ref{table:scanCKM} and ~\ref{table:scanCKMpdg}, showing generically good agreement with experimental observations. The exception is scan 6, $(R_X,R_Y,R_W)$: these ratios leave $v$ only
weakly constrained, so $\theta_{23}$ and $\theta_{13}$ move together by
about 37\% at fixed $|V_{ub}/V_{cb}|$, while the triangle angles,
$\delta_{\rm CP}$ and the minimum of $\langle M_2\rangle$ are unchanged.

In comparison, the PMNS case is less restricted. In addition to the full $\{W, X, Y, Z\}$ set, there is an additional triangle side ratio that scales like $R_W$: $Q_W\equiv Q_{e\tau} =|U_{e3}U_{\tau3}|/|U_{e1}U_{\tau1}| =\sin w/ \sin(\gamma-x+z)$. This is added to the $W$-category. In total, this gives 44 scans. From the definition $w=x+y-z$, four of these scans are over the same space. Hence, we keep $(x,y,z)$ and discard the other three degenerate scans, making 41 independent scans. These are shown in Tables~\ref{table:scanPMNSIO} and \ref{table:scanPMNSNO}. For PMNS with the IO inputs, all 41 scans return mixing angles within 1.2$\sigma$ of their best-fit values and $\delta_{\rm CP}$ between 263$^\circ$ and 278$^\circ$,  retaining the close agreement with experiment. The PMNS NO minima instead exhibit substantially larger departures, particularly in $\theta_{12}$ and $\delta_{\rm CP}$.

\begin{figure*}[tbh]
\centering
\includegraphics[width=\textwidth]{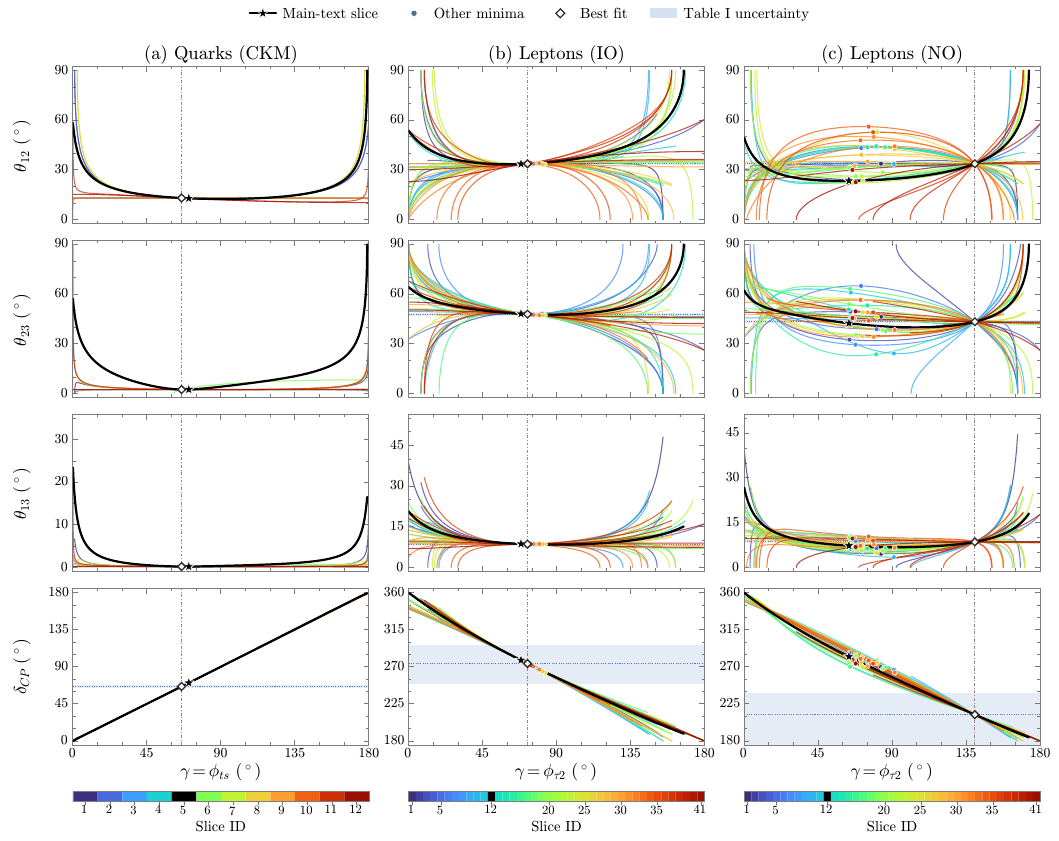}
\caption{Reconstructed PDG parameters versus $\gamma$ for all twelve CKM slices and all forty-one slices per PMNS ordering. Rows correspond to $\theta_{12}$, $\theta_{23}$, $\theta_{13}$, and $\delta_{\rm CP}$; columns correspond to CKM, PMNS IO, and PMNS NO. All axes are linear, with angles in degrees. Colors identify slice IDs in the corresponding tables. A dark curve highlights the main-text slice, and a star marks its magic minimum. Circles mark the other magic minima. Open diamonds mark the best-fit points, and blue bands show the uncertainties quoted in Table~\ref{tab:mixinginputs}. The six NO boundary infima have no minimum marker.}
\label{fig:all-invariant-parameter-scans}
\end{figure*}

The reconstructed PDG mixing angles and phase for all the different scans are summarized in Fig.~\ref{fig:all-invariant-parameter-scans}.

\begingroup
\newcommand{\ckmminpair}[3][c]{
  \shortstack[#1]{\vphantom{$0^{+0}_{-0}$}#2\\
                  \vphantom{$0^{+0}_{-0}$}#3}}
\setlength{\LTcapwidth}{\textwidth}
\setlength{\tabcolsep}{6pt}
\renewcommand{\arraystretch}{1.06}
\begin{longtable*}{@{\extracolsep{0pt plus 1filll}}rlcccc@{}}
\caption{The $db$ unitarity triangle at the CKM minima of the average magic.
We derive the first row from the CKM fit in Table~\ref{tab:mixinginputs}.
For each quantity we take the extrema over $\Delta\chi^2\leq1$, assuming
independent Gaussian errors with the quoted upper and lower $1\sigma$
widths for the four inputs. In the second row, $\alpha$, $\beta$, and
$\gamma$ are determined separately from $B$ decays, and
$R_{db}=(|V_{ud}|/|V_{cd}|)|V_{ub}/V_{cb}|$ is reconstructed using
$|V_{ub}/V_{cb}|=0.093\pm0.003$~\cite{ParticleDataGroup:2026mpi}.
All angles are in degrees. The star marks the representative scan in
the main text.}
\label{table:scanCKM}\\
\toprule
ID & Fixed inputs & $R_{db}$ & $\alpha \,(^\circ)$ & $\beta \,(^\circ)$ & $\gamma \,(^\circ)$ \\
\midrule
\endhead
\bottomrule
\endfoot
\multicolumn{2}{@{}l}{\ckmminpair[l]{Table~\ref{tab:mixinginputs} best fit}{From Individual Measurements}}
 & \ckmminpair{$0.390^{+0.011}_{-0.012}$}{$0.403\pm0.014$}
 & \ckmminpair{$91.0\pm1.6$}{$84.1^{+3.7}_{-3.0}$}
 & \ckmminpair{$22.93^{+0.71}_{-0.73}$}{$22.6^{+0.5}_{-0.4}$}
 & \ckmminpair{$66.1\pm1.4$}{$66.4^{+2.7}_{-2.8}$} \\
\midrule
1 & $x, R_Y, z$ & $0.390$ & $86.6$ & $22.89$ & $70.5$ \\
2 & $x, R_Y, R_Z$ & $0.390$ & $86.6$ & $22.89$ & $70.5$ \\
3 & $R_X, R_Y, z$ & $0.390$ & $86.3$ & $22.88$ & $70.9$ \\
4 & $R_X, R_Y, R_Z$ & $0.390$ & $86.3$ & $22.89$ & $70.8$ \\
5$^\star$\hspace{-0.15cm} & $x, R_Y, R_W$ & $0.390$ & $86.7$ & $22.90$ & $70.4$ \\
6 & $R_X, R_Y, R_W$ & $0.390$ & $86.7$ & $22.90$ & $70.4$ \\
7 & $x, z, R_W$ & $0.390$ & $86.7$ & $22.89$ & $70.4$ \\
8 & $x, R_Z, R_W$ & $0.390$ & $86.7$ & $22.90$ & $70.4$ \\
9 & $R_X, z, R_W$ & $0.389$ & $87.0$ & $22.87$ & $70.1$ \\
10 & $R_X, R_Z, R_W$ & $0.389$ & $87.0$ & $22.87$ & $70.1$ \\
11 & $R_Y, z, R_W$ & $0.390$ & $86.7$ & $22.90$ & $70.4$ \\
12 & $R_Y, R_Z, R_W$ & $0.390$ & $86.7$ & $22.90$ & $70.4$ \\
\end{longtable*}

\begin{longtable*}{@{\extracolsep{0pt plus 1filll}}rlcccc@{}}
\caption{CKM mixing angles and the $CP$ phase in the PDG parametrization
at the minima in Table~\ref{table:scanCKM}. All entries are in degrees.
The first row gives the CKM fit from Table~\ref{tab:mixinginputs}.
We reconstruct the second row from individual measurements of $|V_{us}|$,
$|V_{cb}|$, $|V_{ub}|$, and $\gamma$~\cite{ParticleDataGroup:2026mpi},
neglecting input correlations when propagating the uncertainties.
On the physical CKM branch,
$\delta_{\rm CP}=\gamma+\arcsin(s_{13}\tan\theta_{23}\cot\theta_{12}\sin\gamma)$.}
\label{table:scanCKMpdg}\\
\toprule
ID & Fixed inputs & $\theta_{12} \,(^\circ)$ & $\theta_{23} \,(^\circ)$ & $\theta_{13} \,(^\circ)$ & $\delta_{\rm CP} \,(^\circ)$ \\
\midrule
\endhead
\bottomrule
\endfoot
\multicolumn{2}{@{}l}{\ckmminpair[l]{Table~\ref{tab:mixinginputs} best fit}{Reconstructed from Direct Measurements}}
 & \ckmminpair{$13.01\pm0.04$}{$12.96\pm0.05$}
 & \ckmminpair{$2.401^{+0.046}_{-0.040}$}{$2.333\pm0.075$}
 & \ckmminpair{$0.216\pm0.005$}{$0.223\pm0.009$}
 & \ckmminpair{$66.1\pm1.4$}{$66.4^{+2.7}_{-2.8}$} \\
\midrule
1 & $x, R_Y, z$ & $12.81$ & $2.366$ & $0.209$ & $70.5$ \\
2 & $x, R_Y, R_Z$ & $12.81$ & $2.403$ & $0.213$ & $70.5$ \\
3 & $R_X, R_Y, z$ & $13.00$ & $2.362$ & $0.212$ & $70.9$ \\
4 & $R_X, R_Y, R_Z$ & $13.00$ & $2.401$ & $0.216$ & $70.9$ \\
5$^\star$\hspace{-0.15cm} & $x, R_Y, R_W$ & $12.81$ & $2.426$ & $0.215$ & $70.5$ \\
6 & $R_X, R_Y, R_W$ & $13.00$ & $3.296$ & $0.296$ & $70.5$ \\
7 & $x, z, R_W$ & $12.81$ & $2.367$ & $0.210$ & $70.4$ \\
8 & $x, R_Z, R_W$ & $12.81$ & $2.403$ & $0.213$ & $70.4$ \\
9 & $R_X, z, R_W$ & $13.01$ & $2.369$ & $0.213$ & $70.1$ \\
10 & $R_X, R_Z, R_W$ & $13.01$ & $2.403$ & $0.216$ & $70.1$ \\
11 & $R_Y, z, R_W$ & $12.80$ & $2.367$ & $0.209$ & $70.5$ \\
12 & $R_Y, R_Z, R_W$ & $12.81$ & $2.403$ & $0.213$ & $70.5$ \\
\end{longtable*}
\endgroup

\onecolumngrid
\clearpage
\begingroup
\small
\setlength{\LTcapwidth}{\textwidth}
\setlength{\tabcolsep}{5pt}
\renewcommand{\arraystretch}{1.04}
\newcommand{\pmnsminpair}[3][c]{
  \shortstack[#1]{\vphantom{$0^{+0}_{-0}$}#2\\
                  \vphantom{$0^{+0}_{-0}$}#3}}

\begin{longtable*}{@{\extracolsep{0pt plus 1filll}}rlccccc@{}}
\caption{PMNS parameters at the minima of the average magic for inverted
ordering (IO). The first row uses the NuFIT inputs in
Table~\ref{tab:mixinginputs}~\cite{Esteban:2024eli}. We transform the
quoted mixing-angle intervals to $\sin^2\theta_{ij}$. To obtain the
interval for $\gamma=\phi_{\tau2}$, we minimize and maximize $\gamma$
over $\Delta\chi^2\leq1$, assuming independent Gaussian errors with the
quoted upper and lower $1\sigma$ widths for the four inputs.
The second row gives the JUNO measurement of
$\sin^2\theta_{12}$~\cite{JUNO:2026tap}, the Daya Bay measurement of
$\sin^2\theta_{13}$~\cite{DayaBay:2024nH}, and the T2K estimates and
68\% credible intervals for $\sin^2\theta_{23}$ and $\delta_{\rm CP}$
with the reactor constraint on $\theta_{13}$~\cite{T2K:2026Gd}.
We use JUNO's normal-ordering value for both orderings because the
ordering dependence is below $0.05\sigma$. The star marks the
representative scan in the main text.}
\label{table:scanPMNSIO}\\
\toprule
ID & Fixed inputs & $\sin^2\theta_{12}$ & $\sin^2\theta_{23}$
 & $\sin^2\theta_{13}$ & $\delta_{\rm CP}\, (^\circ)$ & $\gamma\, (^\circ)$ \\
\midrule
\endfirsthead
\multicolumn{7}{c}{\tablename~\thetable{} (continued)}\\
\toprule
ID & Fixed inputs & $\sin^2\theta_{12}$ & $\sin^2\theta_{23}$
 & $\sin^2\theta_{13}$ & $\delta_{\rm CP}\, (^\circ)$ & $\gamma\, (^\circ)$ \\
\midrule
\endhead
\bottomrule
\endfoot
\multicolumn{2}{@{}l}{\pmnsminpair[l]{Table~\ref{tab:mixinginputs} best fit}{Individual experiments}}
 & \pmnsminpair{$0.308^{+0.012}_{-0.011}$}{$0.3036\pm0.0064$}
 & \pmnsminpair{$0.551^{+0.012}_{-0.016}$}{$0.541^{+0.024}_{-0.046}$}
 & \pmnsminpair{$0.02231^{+0.00057}_{-0.00056}$}{$0.02128\pm0.00057$}
 & \pmnsminpair{$274^{+22}_{-25}$}{$283^{+32}_{-34}$}
 & \pmnsminpair{$72^{+24}_{-20}$}{\textemdash} \\
\midrule
1 & $x, y, z$ & $0.309$ & $0.545$ & $0.02222$ & $269$ & $78$ \\
2 & $x, y, R_Z$ & $0.308$ & $0.543$ & $0.02223$ & $270$ & $76$ \\
3 & $x, R_Y, z$ & $0.305$ & $0.552$ & $0.02280$ & $278$ & $68$ \\
4 & $x, R_Y, R_Z$ & $0.305$ & $0.552$ & $0.02279$ & $278$ & $69$ \\
5 & $R_X, y, z$ & $0.308$ & $0.548$ & $0.02216$ & $272$ & $75$ \\
6 & $R_X, y, R_Z$ & $0.308$ & $0.548$ & $0.02219$ & $272$ & $74$ \\
7 & $R_X, R_Y, z$ & $0.305$ & $0.552$ & $0.02278$ & $278$ & $69$ \\
8 & $R_X, R_Y, R_Z$ & $0.305$ & $0.552$ & $0.02277$ & $278$ & $69$ \\
9 & $x, y, R_W$ & $0.310$ & $0.556$ & $0.02225$ & $265$ & $81$ \\
10 & $x, y, Q_W$ & $0.309$ & $0.541$ & $0.02224$ & $269$ & $77$ \\
11 & $x, R_Y, w$ & $0.305$ & $0.557$ & $0.02278$ & $278$ & $68$ \\
12$^\star$\hspace{-0.15cm} & $x, R_Y, R_W$ & $0.305$ & $0.554$ & $0.02279$ & $278$ & $68$ \\
13 & $x, R_Y, Q_W$ & $0.304$ & $0.565$ & $0.02278$ & $278$ & $68$ \\
14 & $R_X, y, w$ & $0.308$ & $0.548$ & $0.02218$ & $272$ & $74$ \\
15 & $R_X, y, R_W$ & $0.307$ & $0.551$ & $0.02209$ & $271$ & $75$ \\
16 & $R_X, y, Q_W$ & $0.308$ & $0.547$ & $0.02223$ & $272$ & $74$ \\
17 & $R_X, R_Y, w$ & $0.305$ & $0.557$ & $0.02276$ & $278$ & $68$ \\
18 & $R_X, R_Y, R_W$ & $0.305$ & $0.554$ & $0.02277$ & $278$ & $69$ \\
19 & $R_X, R_Y, Q_W$ & $0.305$ & $0.564$ & $0.02275$ & $278$ & $68$ \\
20 & $x, z, R_W$ & $0.306$ & $0.552$ & $0.02257$ & $277$ & $70$ \\
21 & $x, z, Q_W$ & $0.307$ & $0.539$ & $0.02251$ & $266$ & $80$ \\
22 & $x, R_Z, w$ & $0.308$ & $0.550$ & $0.02230$ & $274$ & $72$ \\
23 & $x, R_Z, R_W$ & $0.306$ & $0.552$ & $0.02257$ & $276$ & $70$ \\
24 & $x, R_Z, Q_W$ & $0.308$ & $0.544$ & $0.02227$ & $271$ & $76$ \\
25 & $R_X, z, w$ & $0.302$ & $0.539$ & $0.02222$ & $263$ & $83$ \\
26 & $R_X, z, R_W$ & $0.306$ & $0.552$ & $0.02259$ & $277$ & $70$ \\
27 & $R_X, z, Q_W$ & $0.301$ & $0.537$ & $0.02239$ & $264$ & $82$ \\
28 & $R_X, R_Z, w$ & $0.308$ & $0.550$ & $0.02227$ & $273$ & $73$ \\
29 & $R_X, R_Z, R_W$ & $0.306$ & $0.552$ & $0.02259$ & $276$ & $70$ \\
30 & $R_X, R_Z, Q_W$ & $0.307$ & $0.543$ & $0.02221$ & $270$ & $76$ \\
31 & $y, z, R_W$ & $0.308$ & $0.551$ & $0.02242$ & $275$ & $72$ \\
32 & $y, z, Q_W$ & $0.313$ & $0.540$ & $0.02270$ & $267$ & $80$ \\
33 & $y, R_Z, w$ & $0.307$ & $0.549$ & $0.02223$ & $273$ & $73$ \\
34 & $y, R_Z, R_W$ & $0.308$ & $0.551$ & $0.02254$ & $275$ & $71$ \\
35 & $y, R_Z, Q_W$ & $0.309$ & $0.544$ & $0.02232$ & $271$ & $76$ \\
36 & $R_Y, z, w$ & $0.305$ & $0.552$ & $0.02231$ & $275$ & $71$ \\
37 & $R_Y, z, R_W$ & $0.304$ & $0.553$ & $0.02259$ & $277$ & $69$ \\
38 & $R_Y, z, Q_W$ & $0.313$ & $0.547$ & $0.02254$ & $272$ & $74$ \\
39 & $R_Y, R_Z, w$ & $0.305$ & $0.553$ & $0.02235$ & $276$ & $71$ \\
40 & $R_Y, R_Z, R_W$ & $0.305$ & $0.553$ & $0.02259$ & $277$ & $69$ \\
41 & $R_Y, R_Z, Q_W$ & $0.309$ & $0.549$ & $0.02235$ & $273$ & $73$ \\
\end{longtable*}

\clearpage

\begin{longtable*}{@{\extracolsep{0pt plus 1filll}}rlccccc@{}}
\caption{PMNS parameters at the minima of the average magic for normal
ordering (NO). The first row uses the NO fit in
Table~\ref{tab:mixinginputs}~\cite{Esteban:2024eli}. As in
Table~\ref{table:scanPMNSIO}, the limits on $\gamma=\phi_{\tau2}$ are
its extrema over $\Delta\chi^2\leq1$. For NO, this region includes
$\delta_{\rm CP}=180^\circ$, where $\gamma$ reaches $180^\circ$.
The second row uses the same JUNO and Daya Bay measurements as
Table~\ref{table:scanPMNSIO} and the T2K results for NO with the reactor
constraint on $\theta_{13}$~\cite{T2K:2026Gd}. In the six primed scans,
the average magic approaches its infimum at a degenerate endpoint.
Dashes indicate that no parameters are assigned there. The star marks
the representative scan in the main text.}
\label{table:scanPMNSNO}\\
\toprule
ID & Fixed inputs & $\sin^2\theta_{12}$ & $\sin^2\theta_{23}$
 & $\sin^2\theta_{13}$ & $\delta_{\rm CP}\ (^\circ)$ & $\gamma\ (^\circ)$ \\
\midrule
\endfirsthead
\multicolumn{7}{c}{\tablename~\thetable{} (continued)}\\
\toprule
ID & Fixed inputs & $\sin^2\theta_{12}$ & $\sin^2\theta_{23}$
 & $\sin^2\theta_{13}$ & $\delta_{\rm CP}\, (^\circ)$ & $\gamma\, (^\circ)$ \\
\midrule
\endhead
\bottomrule
\endfoot
\multicolumn{2}{@{}l}{\pmnsminpair[l]{Table~\ref{tab:mixinginputs} best fit}{Individual experiments}}
 & \pmnsminpair{$0.308^{+0.012}_{-0.011}$}{$0.3036\pm0.0064$}
 & \pmnsminpair{$0.470^{+0.017}_{-0.014}$}{$0.536^{+0.024}_{-0.051}$}
 & \pmnsminpair{$0.02215^{+0.00057}_{-0.00056}$}{$0.02128\pm0.00057$}
 & \pmnsminpair{$212^{+26}_{-41}$}{$235^{+56}_{-34}$}
 & \pmnsminpair{$140^{+40}_{-30}$}{\textemdash} \\
\midrule
1 & $x, y, z$ & $0.308$ & $0.522$ & $0.00642$ & $270$ & $83$ \\
2$^\prime$\hspace{-0.1cm} & $x, y, R_Z$ & \textemdash & \textemdash & \textemdash & \textemdash & \textemdash \\
3 & $x, R_Y, z$ & $0.166$ & $0.289$ & $0.01340$ & $287$ & $64$ \\
4 & $x, R_Y, R_Z$ & $0.154$ & $0.575$ & $0.01562$ & $278$ & $65$ \\
5 & $R_X, y, z$ & $0.480$ & $0.394$ & $0.01272$ & $274$ & $80$ \\
6 & $R_X, y, R_Z$ & $0.468$ & $0.820$ & $0.00805$ & $278$ & $71$ \\
7 & $R_X, R_Y, z$ & $0.291$ & $0.242$ & $0.02382$ & $285$ & $68$ \\
8 & $R_X, R_Y, R_Z$ & $0.275$ & $0.492$ & $0.03287$ & $280$ & $65$ \\
9$^\prime$\hspace{-0.1cm} & $x, y, R_W$ & \textemdash & \textemdash & \textemdash & \textemdash & \textemdash \\
10 & $x, y, Q_W$ & $0.304$ & $0.168$ & $0.00365$ & $267$ & $91$ \\
11 & $x, R_Y, w$ & $0.152$ & $0.764$ & $0.01152$ & $271$ & $65$ \\
12$^\star$\hspace{-0.15cm} & $x, R_Y, R_W$ & $0.158$ & $0.455$ & $0.01603$ & $282$ & $64$ \\
13 & $x, R_Y, Q_W$ & $0.153$ & $0.599$ & $0.01546$ & $278$ & $64$ \\
14 & $R_X, y, w$ & $0.475$ & $0.641$ & $0.01237$ & $276$ & $75$ \\
15 & $R_X, y, R_W$ & $0.487$ & $0.161$ & $0.00731$ & $278$ & $80$ \\
16 & $R_X, y, Q_W$ & $0.477$ & $0.376$ & $0.01239$ & $269$ & $86$ \\
17 & $R_X, R_Y, w$ & $0.267$ & $0.797$ & $0.02113$ & $270$ & $64$ \\
18 & $R_X, R_Y, R_W$ & $0.274$ & $0.528$ & $0.03275$ & $279$ & $64$ \\
19 & $R_X, R_Y, Q_W$ & $0.269$ & $0.653$ & $0.02982$ & $276$ & $64$ \\
20 & $x, z, R_W$ & $0.194$ & $0.335$ & $0.01149$ & $284$ & $68$ \\
21 & $x, z, Q_W$ & $0.226$ & $0.382$ & $0.00929$ & $268$ & $84$ \\
22 & $x, R_Z, w$ & $0.194$ & $0.700$ & $0.01002$ & $271$ & $71$ \\
23 & $x, R_Z, R_W$ & $0.138$ & $0.515$ & $0.01805$ & $276$ & $65$ \\
24 & $x, R_Z, Q_W$ & $0.158$ & $0.569$ & $0.01498$ & $270$ & $72$ \\
25 & $R_X, z, w$ & $0.634$ & $0.520$ & $0.00704$ & $275$ & $81$ \\
26 & $R_X, z, R_W$ & $0.393$ & $0.323$ & $0.01745$ & $282$ & $72$ \\
27 & $R_X, z, Q_W$ & $0.455$ & $0.384$ & $0.01324$ & $263$ & $92$ \\
28 & $R_X, R_Z, w$ & $0.399$ & $0.699$ & $0.01534$ & $276$ & $71$ \\
29 & $R_X, R_Z, R_W$ & $0.286$ & $0.507$ & $0.03085$ & $278$ & $67$ \\
30 & $R_X, R_Z, Q_W$ & $0.328$ & $0.568$ & $0.02410$ & $271$ & $75$ \\
31 & $y, z, R_W$ & $0.584$ & $0.315$ & $0.01746$ & $277$ & $79$ \\
32 & $y, z, Q_W$ & $0.486$ & $0.385$ & $0.01329$ & $263$ & $91$ \\
33 & $y, R_Z, w$ & $0.550$ & $0.694$ & $0.01598$ & $280$ & $71$ \\
34 & $y, R_Z, R_W$ & $0.688$ & $0.482$ & $0.03237$ & $278$ & $76$ \\
35 & $y, R_Z, Q_W$ & $0.632$ & $0.569$ & $0.02457$ & $274$ & $78$ \\
36$^\prime$\hspace{-0.1cm} & $R_Y, z, w$ & \textemdash & \textemdash & \textemdash & \textemdash & \textemdash \\
37$^\prime$\hspace{-0.1cm} & $R_Y, z, R_W$ & \textemdash & \textemdash & \textemdash & \textemdash & \textemdash \\
38$^\prime$\hspace{-0.1cm} & $R_Y, z, Q_W$ & \textemdash & \textemdash & \textemdash & \textemdash & \textemdash \\
39$^\prime$\hspace{-0.1cm} & $R_Y, R_Z, w$ & \textemdash & \textemdash & \textemdash & \textemdash & \textemdash \\
40 & $R_Y, R_Z, R_W$ & $0.249$ & $0.510$ & $0.02841$ & $278$ & $66$ \\
41 & $R_Y, R_Z, Q_W$ & $0.147$ & $0.579$ & $0.01424$ & $274$ & $68$ \\
\end{longtable*}
\endgroup
\twocolumngrid

\clearpage

\bibliography{refs}

\end{document}